\documentclass[11pt]{article}

\usepackage{graphicx} 
\usepackage[letterpaper, portrait, margin = 1 in]{geometry}
\usepackage{braket}
\usepackage{amsmath}
\usepackage{physics}
\usepackage{amssymb}
\usepackage{comment}
\usepackage{amsthm}
\usepackage{mathtools}
\usepackage{mathrsfs}
\usepackage{enumitem}
\usepackage[section]{placeins}
\usepackage{tikz}
\usepackage{makecell}
\usepackage{subcaption}
\usepackage{float}
\usepackage{nicefrac}
\usepackage{relsize}
\usepackage{bbold}
\usepackage{cancel}
\usepackage{lscape}
\usepackage{xspace}
\usepackage{cite}
\usepackage{authblk}
\usepackage{scalerel}
\usepackage[dvipsnames]{xcolor}
\usepackage{booktabs}
\usepackage{tocloft}
\usepackage{newfloat}
\usepackage[hidelinks]{hyperref}
\usetikzlibrary{arrows.meta, positioning, calc, shapes.geometric}
\setlistdepth{6}
\renewlist{itemize}{itemize}{6}
\setlist[itemize,1]{label=\textbullet}
\setlist[itemize,2]{label=--}
\setlist[itemize,3]{label=*}
\setlist[itemize,4]{label=$\cdot$}
\setlist[itemize,5]{label=\textendash}
\setlist[itemize,6]{label=$\diamond$}

\newcommand{\pr}{\text{PR box}\xspace}
\newcommand{\prs}{\text{PR boxes}\xspace}
\newcommand{\ns}{\text{NS box}\xspace}
\newcommand{\nss}{\text{NS boxes}\xspace}
\newcommand{\PiA}{\smash{\stackrel{\scaleto{\scriptscriptstyle A}{3pt}}{\Pi}}}
\newcommand{\PiB}{\smash{\stackrel{\scaleto{\scriptscriptstyle B}{3pt}}{\Pi}}}
\newcommand{\PiC}{\smash{\stackrel{\scaleto{\scriptscriptstyle C}{3pt}}{\Pi}}}
\newcommand{\FA}{\smash{\stackrel{\scaleto{\scriptscriptstyle A}{3pt}}{\mathrm{F}}}}
\newcommand{\FB}{\smash{\stackrel{\scaleto{\scriptscriptstyle B}{3pt}}{\mathrm{F}}}}
\newcommand{\FC}{\smash{\stackrel{\scaleto{\scriptscriptstyle C}{3pt}}{\mathrm{F}}}}

\newcommand{\QA}{\smash{\stackrel{\scaleto{\scriptscriptstyle A}{3pt}}{\mathrm{Q}}}}
\newcommand{\QB}{\smash{\stackrel{\scaleto{\scriptscriptstyle B}{3pt}}{\mathrm{Q}}}}
\newcommand{\QC}{\smash{\stackrel{\scaleto{\scriptscriptstyle C}{3pt}}{\mathrm{Q}}}}

\newcommand{\ta}{\mathtt{r}}
\newcommand{\tb}{\mathtt{s}}
\newcommand{\tc}{\mathtt{t}}
\newcommand{\Ta}{\mathtt{R}}
\newcommand{\Tb}{\mathtt{S}}
\newcommand{\Tc}{\mathtt{T}}
\newcommand{\taset}{\mathcal{R}}
\newcommand{\tbset}{\mathcal{S}}
\newcommand{\tcset}{\mathcal{T}}

\newcommand{\idt}{\mathbb{1}}

\newtheorem{proposition}{Proposition}
\newtheorem{lemma}{Lemma}
\newtheorem{theorem}{Theorem}
\newtheorem{corollary}{Corollary}
\newtheorem{rem}{Theorem}

\newtheorem{prop}{Proposition}

\newtheorem{cor}{Corollary}

\DeclareFloatingEnvironment[name=Box]{mybox}

\usepackage{etoolbox}
\makeatletter
\patchcmd{\maketitle}{\rlap}{}{}{}
\makeatother

\title{\vspace{-1.5cm}Bipartite Nonsignalling Resources and Tripartite Quantum States Are Not Universal for Tripartite Nonsignalling Correlations}

\author[1, 2]{Claude Crépeau}
\author[3]{Rémi Ligez}
\author[4,\textdagger]{Gurleen Padda}
\author[4]{Dave Touchette}

\affil[1]{Inria, France}
\affil[2]{Département de génie logiciel et des technologies de l'information,  Département de génie électrique \& Institut KÉTS, École de technologie supérieure, Montréal, Canada}
\affil[3]{Département d’informatique et de recherche opérationnelle, Université de Montréal, Montréal, Canada}
\affil[4]{Département d’informatique \& Institut Quantique, Université de Sherbrooke, Sherbrooke, Canada}

\date{}

\begin{document}
\maketitle
\begingroup
\renewcommand\thefootnote{\textdagger}
\footnotetext{\texttt{gurleen.padda@usherbrooke.ca}}
\endgroup
\begin{abstract}
    A central question in the study of Bell nonlocal correlations is whether there exists a universal unit of nonlocality, by which any nonsignalling~(NS) correlation can be simulated using local operations and shared randomness. The Popescu--Rohrlich~(PR) box was proposed as a candidate unit, and while it can approximate all bipartite NS correlations, it is known to be insufficient for reproducing certain tripartite quantum correlations. Motivated by the observation that \prs cannot be used to reproduce quantum teleportation, we study a resource set that contains all bipartite NS resources and tripartite quantum states, which can be used to simulate classical-quantum \prs and tripartite quantum states. We show that there exists a three-player nonlocal game that cannot be won perfectly using a finite number of bipartite NS resources and tripartite quantum states, and we identify a black-box tripartite NS resource that can win this game perfectly. Consequently, there exists a tripartite NS correlation that cannot be perfectly simulated by the aforementioned resource set.
\end{abstract}
\tableofcontents
\newpage
\section{Introduction}
\subsection{Motivation and Prior Work}
Quantum mechanics predicts correlations between spatially separated measurement outcomes that cannot be explained by any theory in which results are predetermined by local variables~\cite{bell1964einstein}. This phenomenon, known as Bell nonlocality, was originally proposed as evidence that quantum mechanics might be incomplete~\cite{einstein1935can} and was later formalised to address this concern~\cite{bell1964einstein, Clauser_1969}. These earlier works motivated the study of the full set of correlations consistent with relativistic causality, known as nonsignalling~(NS) correlations~\cite{Popescu1994QuantumNA}, which includes quantum correlations.

A central question in the study of nonlocal correlations is whether there exists a universal unit of nonlocality, by which any NS correlation can be obtained when combined with local operations and shared randomness~(LOSR). The Popescu--Rohrlich (PR) box~\cite{Popescu1994QuantumNA} was originally proposed as a candidate unit of nonlocality~\cite{barrett_popescu-rohrlich_2005}. It is a bipartite resource that when given a pair of bits ${(x,y) \in \{0,1\}^{2}}$ as input, outputs a pair of bits $(a,b) \in \{0,1\}^{2}$ according to the following NS distribution
\begin{equation}
 \Pr[a, b|x, y] = 
    \begin{cases}
       \frac{1}{2} &\mbox{if } a\oplus b = x\cdot y\,,\\
       0 &\mbox{otherwise}\,.
    \end{cases}
\end{equation}
It was shown to be sufficient to simulate all bipartite NS correlations up to a small probability of error in certain cases~\cite{barrett_popescu-rohrlich_2005, Dupuis_2007, forster_bipartite_2011}. 
It was also
shown early on, however, that there exist multipartite quantum correlations that cannot be simulated using any number of \prs shared between each pair of players~\cite{barrett_popescu-rohrlich_2005}. This establishes that \prs are not a universal unit of nonlocality. Subsequent works have 
tightened this limitation, where it has been shown that certain tripartite quantum correlations are irreducible to bipartite NS correlations~\cite{chao2017, Coiteux_Roy_2021_A, ligez_2026}.

These results raise a natural question about the origin of the failure of \prs as a universal resource. The CHSH$+1$ game~\cite{chao2017}, a game that extends the CHSH game~\cite{Clauser_1969} to three players (see Table~\ref{tab:game} for the
CHSH$+1$ game rules) and that was used to demonstrate that PR boxes cannot approximate certain tripartite quantum correlations, is designed to take advantage of the fact that \prs cannot be used to reproduce quantum teleportation~\cite{short2006, short_2010, skrzypczyk_2009}.
More specifically, there is no operation analogous
to joint measurements on quantum states that could make meaningful use of multiple~\prs 
simultaneously. The 
inability to reproduce quantum teleportation points to the fact that if, for example, Alice and Bob share a \pr and Bob and Charlie share one as well, there is no local operation Bob can perform that would allow the players to reproduce 
the correlations of a \pr shared between Alice and Charlie. By contrast, if we replace these \prs with Einstein--Podolsky--Rosen
(EPR) pairs~\cite{einstein1935can}, Bob can produce an EPR pair between Alice and Charlie by performing a joint measurement on both of his shares of the states~\cite{pan_1998}. Making use of multiple \prs together in a strategy is usually done through wirings, where the output of one box is used to determine the input to another~\cite{barrett_nonlocal_2005, forster_bipartite_2011}. \prs are therefore inherently classical objects in their interface, since a player equipped with quantum computational abilities can only use 
the \prs individually and operate 
solely on their classical inputs and outputs. This points to the possibility that the observed limitations of \prs stem from the classical nature of their input-output structure.

In this paper, we investigate
whether 
classical-quantum \prs~\cite{ferrera2023classicaltoquantum}, which we define below, together with shared
tripartite quantum states 
and LOSR, are sufficient to overcome these limitations and 
simulate all tripartite NS correlations. This
is an intermediate quantum generalisation of the framework studied in Ref.~\cite{chao2017}, where players share arbitrary bipartite NS resources with classical inputs and outputs and tripartite shared randomness. We prove that even when players are allowed access to classical-quantum \prs and tripartite quantum states, 
the CHSH$+1$ game cannot be won perfectly and we also identify a tripartite NS correlation that achieves perfect success in this game. Therefore, classical-quantum \prs and tripartite quantum states are unable to simulate all tripartite NS correlations. 
Our result is a step towards understanding whether there are more fundamental limitations, beyond the classical interface of \prs, that hinder them in reproducing 
the full set of tripartite NS correlations.

\begin{table}
\renewcommand{\arraystretch}{1.25}
    \centering
    \begin{tabular}{c|c|c}
         Inputs $(x, y, z)$ & $\Pr[x, y,z]$ & Predicate \\\hline
         $(0, 0, 0)$& $\frac{1}{4}$&$a=c$\\
         $(0, 0, 1)$& $\frac{1}{8}$&$a=b$\\
         $(0, 1, 0)$&$\frac{1}{4}$&$a=c$\\
         $(0, 1, 1)$& $\frac{1}{8}$&$a=b$\\
         $(1, 0, 1)$& $\frac{1}{8}$&$a\oplus b \oplus c = 0$\\
         $(1, 1, 1)$&$\frac{1}{8}$&$a\oplus b \oplus c = 1$\\
    \end{tabular}
    \caption{A summary of the CHSH$+1$ game listing the probability that each question is asked and the winning predicates. The variables $x, y$ and $z$ are used to denote Alice, Bob and Charlie's respective binary game inputs whereas $a, b$ and $c$ are used to denote their respective binary outputs. 
    }
    \label{tab:game}
\end{table}

\subsection{Classical-Quantum PR Boxes}
NS 
boxes with quantum inputs and outputs were first introduced in the study of Bell nonlocality as quantum causal maps~\cite{beckman2001, piani2006}. The classical-quantum \pr we study here is a NS classical-quantum channel that maps classical bits $(x, y) \in \{0, 1\}^{2}$ to the Hilbert space $\mathcal{H}_{A}\otimes\mathcal{H}_{B}$
and has the following output distribution:
\begin{equation}
    \ket{\psi^{xy}_{AB}} =
    \begin{cases}
        \displaystyle
        \frac{\ket{00}+\ket{11}}{\sqrt{2}}
        & \text{if } x\cdot y = 0\,, \vspace{3mm} \\[6pt]
        \displaystyle
        \frac{\ket{01}+\ket{10}}{\sqrt{2}}
        & \text{if } x\cdot y = 1 \,.
    \end{cases}
\end{equation}
We refer to this channel 
as a classical-quantum \pr, since it is a quantum generalisation of the standard \pr, which we henceforth refer to as a classical \pr. With this resource, the players now have the possibility to perform 
joint measurements on the outputs they receive from multiple boxes. 

The classical-quantum \pr
can be simulated by other known NS resources, specifically a classical \pr and an EPR pair~\cite{ferrera2023classicaltoquantum}. If each player who uses this resource measures their share of the output state in the computational basis, they will reproduce the statistics of the classical \pr. It is also obvious that this resource can be used to obtain an EPR pair. Classical-quantum \prs are therefore equivalent to classical \prs and EPR pairs, under finite access to each resource. This simplifies our analysis, since it suffices to consider the setting where Alice, Bob and Charlie share a finite number of classical \prs and EPR pairs, in addition to a
tripartite quantum state. 

It has been shown in Ref.~\cite{broadbent_popescu-rohrlich_2016}
that combining classical \prs with EPR pairs allows two parties to perform efficient, instantaneous nonlocal quantum computation, which can then be used to demonstrate a quantum analogue of the collapse of communication complexity under NS correlations~\cite{vandam2005implausibleconsequencessuperstrongnonlocality}.
This suggests that the combination of classical \prs and quantum entanglement can enable tasks beyond what is achievable using either resource alone. The close connection between this collapse in the classical setting and the universality of classical \prs for bipartite NS correlations~\cite{barrett_popescu-rohrlich_2005, forster_bipartite_2011} further highlights the relevance of studying this 
set of resources. 
To make our results as broadly applicable as possible,
we consider the setting where each pair of players shares a finite number of arbitrary \nss with classical inputs and outputs, which we refer to as classical \nss, in addition to a finite number of EPR pairs and an arbitrary finite-dimensional tripartite quantum state.

It turns out that our analysis does not require any further assumptions about the nature of the quantum states used. The results remain valid even if the EPR pairs are replaced with arbitrary finite-dimensional bipartite states, so we can treat these states as part of the tripartite quantum state. We therefore assume that the players share $N$ classical \nss between each pair of players, as well as  an arbitrary finite-dimensional tripartite quantum state.

\subsection{Results}
Our main results show that bipartite NS resources together with a tripartite quantum state are insufficient to perfectly simulate all tripartite NS correlations. This extends beyond
existing results that have only proven the impossibility of simulating tripartite quantum correlations with bipartite NS resources~\cite{chao2017, Coiteux_Roy_2021_A, ligez_2026}. 
Our results also establish
the first impossibility result for nonlocal game strategies involving bipartite classical \nss and tripartite quantum states. We summarise our results below.

\begin{rem}[Informal version of Theorem~\ref{thm:main}]
For the CHSH$+1$ game, the winning probability of any strategy employing a finite number of classical \nss between each pair of players together with a tripartite quantum state is strictly less than $1$. 
\end{rem}
\noindent We identify a NS tripartite resource that wins the CHSH$+1$ game perfectly (Proposition~\ref{prop:correlation}), 
and we then apply Theorem~\ref{thm:main} to obtain the following corollary:
\begin{cor}[Informal version of Corollary~\ref{cor:bip}]
    A finite number of bipartite classical NS boxes 
    together with a tripartite quantum state are insufficient to perfectly simulate all tripartite NS correlations.
\end{cor}
\noindent We also use the equivalence between classical-quantum \prs and classical \prs with EPR pairs to obtain the following corollary: 
\begin{cor}[Informal version of Corollary~\ref{cor:main}]
    A finite number of classical-quantum \prs together with a tripartite quantum state are insufficient to perfectly simulate all tripartite NS correlations.
\end{cor}
\noindent As an auxiliary result, we 
prove a converse establishing the optimality of the quantum strategy for the CHSH$+1$ game given in Ref.~\cite{chao2017} (Proposition~5.1 therein) 
which 
uses a Greenberger--Horne--Zeilinger (GHZ) state~\cite{greenberger1989}:
\begin{rem}[Informal version of Theorem~\ref{thm:converse}]
    The optimal winning probability for the CHSH$+1$ game when the players only share a tripartite quantum state is $1-\frac{1}{2}\sin^{2}\left(\frac{\pi}{8}\right)$,
    which is achievable using a single 
    GHZ state.
\end{rem}
\noindent To prove Theorem~\ref{thm:main}, we develop a number of intermediate results, notably the following proposition, which together with Tsirelson's bound~\cite{cirelson1980quantum}, proves that there does not exist a perfect strategy for the standard two-player CHSH game using a bipartite quantum state, and \nss that Alice can only use for one predetermined input of the game. This constitutes a new result for the CHSH game.  
\begin{prop}[Informal version of Proposition~\ref{prop:sub}]
        Suppose that Alice and Bob play the standard CHSH game using a bipartite quantum state, as well as \nss that Alice only uses for one predetermined input of the game, while Bob may use them on any game input. If there exists a strategy that achieves a perfect winning probability for the CHSH game using these resources, then there also exists a perfect strategy in which the players only use the bipartite quantum state. 
\end{prop}
\noindent Theorem~\ref{thm:main} is proven by contradiction and shows that if there existed a perfect strategy for the CHSH$+1$ game using classical \nss and a tripartite quantum state, then there would exist a perfect quantum strategy for the CHSH game. The proof is outlined as follows: 
\begin{enumerate}
    \item Let $S$ be an arbitrary strategy for the CHSH$+1$ game 
    that uses 
    classical \nss and a tripartite quantum state. 
    We demonstrate the existence of a new strategy $S'$, where all players behave 
    exactly as they do in $S$, except Alice when she receives input $X=0$. On this input, she ignores 
    the \nss she shares with Bob in favour of fixed values that do not decrease their chances of winning the game 
    when $Z=0$, in which case Alice's output only needs to be coordinated with Charlie's. 

    \item We show that the losing probability of the strategy $S$ in the CHSH$+1$ game has a lower bound proportional to the losing probability of the strategy $S'$ in a game we call the CHSH mod Charlie game.
    
    \item We then show that the losing probability of the strategy $S'$ in the CHSH mod Charlie game must be greater than $0$, since otherwise there would exist a perfect quantum strategy for the CHSH game, contradicting Tsirelson's bound.
\end{enumerate}
Replacing the Alice-Bob \nss with fixed values may at first seem somewhat counter-intuitive. In the following section, we give a local deterministic strategy for the CHSH$+1$ game that achieves the same winning probability as the optimal strategy when the players share classical \nss and no tripartite quantum state (Proposition~\ref{prop:det_strat}).

The remainder of the paper is divided as follows. We formally present 
the CHSH$+1$ game in Section~\ref{sec:chsh_game}. In Section~\ref{sec:notation}, we introduce 
the necessary notation and formalism needed to describe strategies involving the resources we are interested in studying. Section~\ref{sec:lemmas} is devoted to motivating and proving the intermediate results needed to obtain our main results, which can then be found in Section~\ref{sec:main}.

\section{The CHSH$+1$ Game}
\label{sec:chsh_game}
The CHSH$+k$ game~\cite{chao2017}
extends the standard CHSH nonlocal game to $k+2$ players, in a way
that enables those sharing a $(k+2)$-partite GHZ state to achieve a higher winning probability than any strategy relying on arbitrary NS correlations amongst all \mbox{$(k+1)$}-player subsets. We focus on the CHSH$+1$ game, the $k=1$ instance of CHSH$+k$, involving three players:
Alice, Bob and Charlie.
The game uses binary inputs \((x,y,z) \in \{0,1\}^{3}\) and binary outputs \((a,b,c) \in \{0,1\}^{3}\). The corresponding random variables are denoted with capital letters, i.e. $X, Y, Z, A, B, C$. 
The rules of the game are as follows:
\begin{itemize}
    \item On inputs $X=0, Y\in \{0, 1\}, Z=0$, Alice and Charlie must output the same value, so they would like that $A=C$. 
    \item On inputs $X=0, Y\in \{0, 1\}, Z=1$, Alice and Bob must output the same value, so they would like that $A = B$.
    \item On inputs $X=1, Y\in \{0, 1\}, Z=1$, Alice, Bob and Charlie must give outputs that satisfy $A \oplus B \oplus C = Y$.
\end{itemize}
Note that the inputs $X=1, Y\in \{0, 1\}, Z=0$ are never given by the referee and the first set of inputs ($X=0, Y\in \{0, 1\}, Z=0$) are given twice as often as either of the other two sets of inputs. This is summarised in Table~\ref{tab:game}. The losing probability of a given strategy $S$ for this game is:
\begin{align}
    \Pr_{S}[\textnormal{Lose CHSH\text{$+1$}}]&= \frac{1}{8}\bigg(2\Pr_{S}[A\neq C|000]+\Pr_{S}[A\neq B|001]+2\Pr_{S}[A\neq C|010] \nonumber\\
    &+\Pr_{S}[A\neq B|011]
    +\Pr_{S}[A\oplus B \oplus C = 1|101] +\Pr_{S}[A\oplus B \oplus C = 0|111]\bigg) \,,
\end{align}
in which we adopted the convention that whenever all three players' inputs appear in the conditioning of a probability expression, they are written as the concatenated string $xyz$.

The optimal winning probability for the CHSH$+1$ game when the players share bipartite classical \nss and tripartite shared randomness is at most $1-\frac{1}{8} = 0.875$, and when the players share only a GHZ state, they can achieve a winning probability of 
$1-\frac{1}{2}\sin^{2}\left(\frac{\pi}{8}\right) \approx 0.927$~\cite{chao2017}. The following proposition shows that strategies using bipartite classical \nss and tripartite shared randomness can do no better than a local deterministic strategy for the CHSH$+1$ game.
\begin{proposition}
\label{prop:det_strat}
    There exists a local deterministic strategy for the CHSH$+1$ game that achieves the same winning probability as the best strategy using any finite number of bipartite classical \nss.
\end{proposition}
\begin{proof}
    Consider the strategy $S$ where Alice and Charlie both always output $0$ and Bob outputs $y$. This strategy will only lose on input $(0,1,1)$, which occurs with probability $\frac{1}{8}$, and therefore
    \begin{equation}
        \Pr_{S}[\textnormal{Win  CHSH\text{$+1$}}] = 0.875 \,.
    \end{equation}
\end{proof}
\noindent In the following proposition, 
we prove that there exists a tripartite NS resource that wins the CHSH$+1$ game with probability $1$.
\begin{proposition}
\label{prop:correlation}
    There exists a tripartite NS resource that can be used to win the CHSH$+1$ game perfectly.
\end{proposition}
\begin{proof}
    Consider a black-box resource shared by the three players such that for each tuple of inputs given to the box, it returns an output tuple drawn uniformly at random from the corresponding ``allowed outputs" listed in Table~\ref{tab:box}. One can easily verify that the marginal distribution on any subset of the players' outputs from this box conditioned on their own inputs remains the same when further conditioned on any additional inputs from players outside this subset, establishing that the correlation produced is NS. Let $S$ be the strategy where each player inputs their game input to this resource, and returns its output as their final game output. By the construction of this resource, we have that
    \begin{equation}
        \Pr_{S}[\textnormal{Win CHSH\text{$+1$}}]=1\,.
    \end{equation}
\end{proof}

\begin{table}
    \centering
    \begin{tabular}{c|c}
         Inputs $(x, y, z)$ & Allowed outputs $(a, b, c)$\\\hline
         $(0, 0, 0)$& $(0, 0, 0)$ or $(1, 1, 1)$\\
         $(0, 0, 1)$& $(0, 0, 0)$ or $(0, 0, 1)$ or $(1, 1, 0)$ or $(1, 1, 1)$\\
         $(0, 1, 0)$& $(0, 0, 0)$ or $(1, 1, 1)$\\
         $(0, 1, 1)$& $(0, 0, 0)$ or $(0, 0, 1)$ or $(1, 1, 0)$ or $(1, 1, 1)$\\
         $(1, 0, 0)$& $(0, 0, 0)$ or $(0, 1, 1)$ or $(1, 0, 0)$ or $(1, 1, 1)$\\
         $(1, 0, 1)$& $(0, 0, 0)$ or $(0, 1, 1)$ or $(1, 0, 1)$ or $(1, 1, 0)$\\
         $(1, 1, 0)$& $(0, 0, 0)$ or $(0, 1, 1)$ or $(1, 0, 0)$ or $(1, 1, 1)$\\
         $(1, 1, 1)$& $(0, 0, 1)$ or $(0, 1, 0)$ or $(1, 0, 0)$ or $(1, 1, 1)$\\
    \end{tabular}
    \caption{An NS correlation
    that wins the CHSH$+1$ game with probability $1$. The distribution is defined such that for each set of inputs $(x, y, z)$, $\Pr[a, b, c|x, y, z]$ is a uniform distribution over the allowed outputs listed for those inputs. 
    }
    \label{tab:box}
\end{table}

\section{Notation and Formalism}
\label{sec:notation}

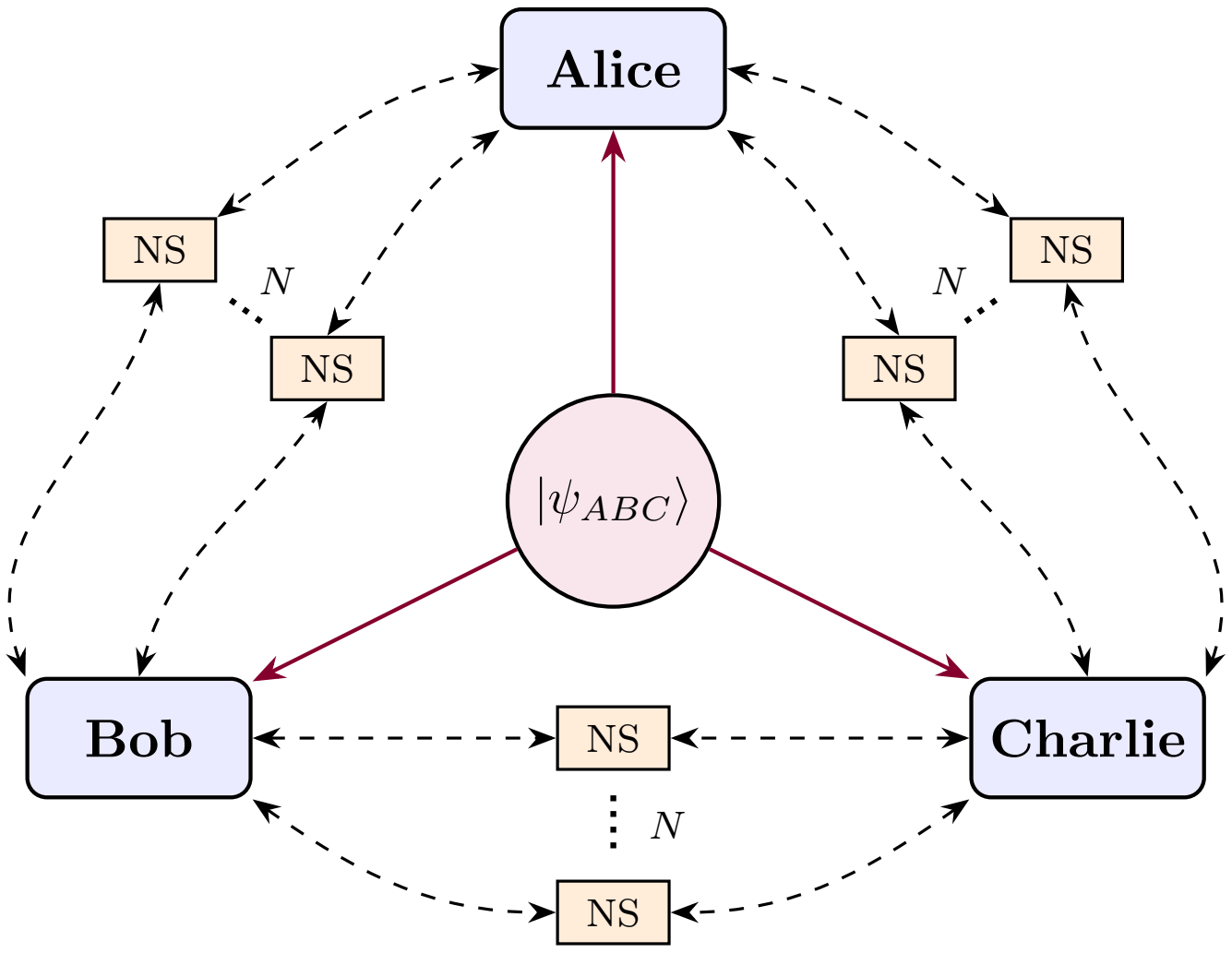
\begin{figure}
\centering
    \begin{tikzpicture}[
    >=Stealth,
    player/.style={
        draw, rounded corners=4pt, thick,
        minimum width=1.6cm, minimum height=0.85cm,
        fill=blue!8, font=\bfseries
    },
    qstate/.style={
        draw, circle, thick,
        minimum size=1.15cm,
        fill=purple!10, font=\small
    },
    nsbox/.style={
        draw, rectangle, semithick,
        minimum width=0.8cm, minimum height=0.42cm,
        fill=orange!15, font=\scriptsize
    },
    qwire/.style={thick, purple!70!black, ->},
    cwire/.style={semithick, dashed, <->},
    dots/.style={dotted, very thick, shorten >=5pt, shorten <=5pt}
]

\node[player] (A) at (0, 3.2) {Alice};
\node[player] (B) at (-3.4, -1.6) {Bob};
\node[player] (C) at (3.4, -1.6) {Charlie};

\node[qstate] (psi) at (0, 0.1) {$\ket{\psi_{ABC}}$};
\draw[qwire] (psi) -- (A);
\draw[qwire] (psi) -- (B);
\draw[qwire] (psi) -- (C);

\node[nsbox] (AB1) at (-2.05, 1.05) {$\mathrm{NS}$};
\node[nsbox] (ABN) at (-3.25, 1.90) {$\mathrm{NS}$};
\draw[dots] (AB1) -- node[pos=0.5, anchor=south west, inner sep=2.5pt, font=\scriptsize] {$N$} (ABN);

\draw[cwire] (A.south west) to[out=215, in=55] (AB1.north);
\draw[cwire] (B.north) to[out=75, in=235] (AB1.south);

\draw[cwire] (A.west) to[out=190, in=35] (ABN.north east);
\draw[cwire] (B.north west) to[out=110, in=255] (ABN.south);

\node[nsbox] (AC1) at (2.05, 1.05) {$\mathrm{NS}$};
\node[nsbox] (ACN) at (3.25, 1.90) {$\mathrm{NS}$};
\draw[dots] (AC1) -- node[pos=0.5, anchor=south east, inner sep=2.5pt, font=\scriptsize] {$N$} (ACN);

\draw[cwire] (A.south east) to[out=-35, in=125] (AC1.north);
\draw[cwire] (C.north) to[out=105, in=-55] (AC1.south);

\draw[cwire] (A.east) to[out=-10, in=145] (ACN.north west);
\draw[cwire] (C.north east) to[out=70, in=-75] (ACN.south);

\node[nsbox] (BC1) at (0, -1.6) {$\mathrm{NS}$};
\node[nsbox] (BCN) at (0, -2.85) {$\mathrm{NS}$};
\draw[dots] (BC1) -- node[pos=0.5, right=3pt, font=\scriptsize] {$N$} (BCN);

\draw[cwire] (B.east) -- (BC1.west);
\draw[cwire] (C.west) -- (BC1.east);

\draw[cwire] (B.south east) to[out=-35, in=180] (BCN.west);
\draw[cwire] (C.south west) to[out=215, in=0] (BCN.east);

\end{tikzpicture}
\caption{The tripartite resource setup. Alice, Bob, and Charlie share a finite-dimensional quantum state $\ket{\psi_{ABC}}$ and $N$ classical bipartite \nss per pair (dashed arrows), giving each player access to $2N$ boxes.}
\label{fig:setup}
\end{figure}

In this section, we develop the notation and formalism needed in order to study the winning probabilities of strategies involving classical \nss and an arbitrary finite-dimensional tripartite quantum state. Each classical \ns is bipartite, so it receives two inputs and returns two outputs, and each input and output alphabet can be of arbitrary fixed size. Each pair of players is assumed to share $N$ classical \nss, 
so each player has access to a total of $2N$ \nss, and there are $3N$ \nss shared overall amongst the players. We assume the players have access to a finite-dimensional tripartite quantum state $\ket{\psi_{ABC}}$, which also includes any local auxiliary qubits needed. This is depicted in Figure~\ref{fig:setup}.

We now describe the variables used by Alice in her strategy. Table~\ref{tab:random_var_alice} in Appendix~\ref{app:notation} lists these variables alongside Bob's and Charlie's, as well as some additional variables used only in proofs included in the appendices. The model we use to describe strategies involving these resources allows players to use the outputs of one or more previously used resources to decide which resource to use next and how to use it.
Without loss of generality, each player’s strategy alternates between performing a local
quantum
measurement, that is chosen based on all previous resource outcomes, on their share of the quantum state, and using the measurement outcome to determine which \ns to query and with what input. Since each player has access to local auxiliary qubits, these
quantum
measurements can be assumed to be projective measurements~\cite{naimark1943representation, nielsen2010quantum}.
Once all the \nss are used, the players perform 
a final positive operator-valued measurement (POVM) 
on the state to determine their final output. While this final measurement could also be projective, it is simpler in the upcoming proofs to assume it is a POVM.

We assume that each of the $3N$ \nss is assigned a unique index. 
We use $(i_\ell,u_\ell)$ to denote the outputs of the $\ell^{\text{th}}$ quantum measurement Alice performs in her strategy, where $i_\ell$ indicates the index of the \ns
she should use next and $u_\ell$ indicates which input to give it. We use $\alpha_{i_{\ell}}$ to denote the output she receives from that box.
We use $I_{\ell}, U_{\ell}$ and $\mathscr{A}_{i_{\ell}}$ to denote the random variables associated with $i_\ell,u_\ell$ and $\alpha_{i_{\ell}}$ respectively. The classical outcomes obtained by Alice up to this point are stored in a local transcript
denoted
\begin{equation}
    \ta_{\ell}=\left( \left(i_1,u_1,\alpha_{i_{1}}\right), \hdots, \left(i_\ell,u_\ell,\alpha_{i_{\ell}}\right) \right) \,.
\end{equation}
The measurement Alice performs next may depend on her game input $x$ and all the outcomes she has obtained from previously used resources.
Thus, we denote Alice's $(\ell+1)^{\text{th}}$ projective measurement by
\begin{align}
   \PiA^{x,\ta_{\ell}}=\left\{\PiA^{x,\ta_{\ell}}_{i,u}\right\}_{i \in \mathcal{I}(\ta_{\ell}), u \in \mathcal{U}_{i}} \,,
\end{align}
where $\mathcal{I}(\ta_{\ell})$ is the set of indices of unused \nss available to Alice once the transcript $\ta_{\ell}$ has been generated and $\mathcal{U}_{i}$ is the set of possible inputs for box $i$.

Without loss of generality, we require that each player's strategy uses all $2N$ \nss they have access to.
This still allows for strategies in which a player may not wish to use all their \nss. After a player has used all the \nss they wish to use and performed all relevant projective measurements, any remaining \nss can be given arbitrary inputs, with trivial quantum measurements inserted between them. Such measurements can also be used in strategies to model cases where multiple \nss are used in sequence without performing quantum measurements in between.

Once all the \nss are used, Alice holds the complete transcript $\ta$,
\begin{equation}
    \ta=\left( \left(i_1,u_1,\alpha_{i_{1}}\right), \hdots, \left(i_{2N},u_{2N},\alpha_{i_{2N}}\right) \right) \,.
\end{equation}
Alice performs a final POVM on her share of the state to determine her final output, which we denote by
\begin{equation}
   \FA^{x, \ta}=\left\{ \rule{0pt}{2.5ex}\FA^{x, \ta}_{a} \right\}_{a \in \{0,1\}} \,.
\end{equation}
Alice's strategy is summarised in Box~\ref{box:strat}, and is depicted as a tree in Figure~\ref{fig:tree_strat}. In Appendix~\ref{app:notation}, we present an expression for the joint probability on the players' final game outputs using strategies of this form.
    \begin{mybox}
    \renewcommand{\figurename}{Box}
    \centering
    \setlength{\fboxsep}{8pt} 
    \fbox{
        \begin{minipage}{0.92\textwidth}
            \textbf{Alice's strategy}
            \vspace{0.5em}
            \hrule
            \vspace{0.75em}
            
            \begin{enumerate}
                \item For $\ell \in \left\{1,\dots, 2N\right\}$:
                \begin{enumerate}
                    \item Perform the quantum measurement $\PiA^{x, \ta_{\ell-1}}$, where $\ta_{0}$ denotes 
                    an empty transcript, 
                    to obtain 
                    outputs $(i_{\ell}, u_{\ell})$.
                    \item Input $u_{\ell}$ into \ns labelled 
                    $i_{\ell}$ to obtain 
                    output $\alpha_{i_{\ell}}$.
                    \item Update $\ta_{\ell} = \ta_{\ell-1}\circ (i_{\ell}, u_{\ell}, \alpha_{i_{\ell}})$. 
                \end{enumerate}
                \item Apply POVM $\FA^{x, \ta}$ to obtain 
                final output $a$.
            \end{enumerate}
        \end{minipage}
    }
    \caption{A general strategy for Alice using \nss and quantum measurements. Analogous strategies can be defined for Bob and Charlie. We use $\circ$ to denote the operation of appending a new element to the transcript.}
    \label{box:strat}
\end{mybox}

    \begin{figure}
    \centering
    \begin{tikzpicture}[
    >=Stealth,
    qmeas/.style={
        draw, rounded corners=5pt, thick,
        fill=blue!10, minimum width=1.8cm, minimum height=0.68cm,
        font=\small
    },
    boxnode/.style={
        draw, rectangle, thick,
        fill=orange!15, minimum width=1.25cm, minimum height=0.58cm,
        font=\small
    },
    povm/.style={
        draw, rounded corners=5pt, thick,
        fill=green!12, minimum width=1.8cm, minimum height=0.68cm,
        font=\small
    },
    elbl/.style={font=\scriptsize, fill=white, inner sep=1.5pt},
    branch/.style={semithick, black!65},
    tlbl/.style={anchor=west, font=\scriptsize, text=black!80},
    outlbl/.style={below, font=\small, text height=1.8ex, text depth=0.2ex}
]

\node[qmeas] (M1) at (0, 0) {$\PiA^{x, \ta_0}$};
\draw[->] (0, 0.85) node[above, font=\small] {$x$} -- (M1.north);

\node[boxnode] (B1L) at (-2.5, -1.65) {$\mathrm{NS}_{i_1}$};
\node[boxnode] (B1R) at (2.5, -1.65) {$\mathrm{NS}_{i_1'}$};

\draw[->] (M1.south) -- node[elbl, pos=0.5] {$(i_1, u_1)$} (B1L.north);
\foreach \x in {-0.75, -0.35, 0.65} {
    \draw[branch] (M1.south) -- (\x, -1.15);
    \draw[dotted, thick, black!65] (\x, -1.15) -- (\x, -1.7);
}
\node[font=\small] at (0.15, -1.3) {$\cdots$};
\draw[->] (M1.south) -- node[elbl, pos=0.5] {$(i_1', u_1')$} (B1R.north);

\node[qmeas] (M2L) at (-4.2, -3.3) {$\PiA^{x, \ta_1}$};
\node[qmeas] (M2R) at (-0.8, -3.3) {$\PiA^{x, \ta_1'}$};

\draw[->] (B1L.south) -- node[elbl, pos=0.5] {$\alpha_{i_1}$} (M2L.north);
\foreach \x in {-3.00, -2.65, -2.00} {
    \draw[branch] (B1L.south) -- (\x, -2.75);
    \draw[dotted, thick, black!65] (\x, -2.75) -- (\x, -3.3);
}
\node[font=\small] at (-2.32, -2.9) {$\cdots$};
\draw[->] (B1L.south) -- node[elbl, pos=0.5] {$\alpha_{i_1}'$} (M2R.north);

\draw[dotted, thick] (B1R.south) -- ++(0, -0.75);
\draw[dotted, thick] (M2R.south) -- ++(0, -0.75);

\foreach \x in {-3.80, -3.45, -2.70} {
    \draw[branch] (M2L.south) -- (\x, -4.35);
    \draw[dotted, thick, black!65] (\x, -4.35) -- (\x, -4.85);
}
\node[font=\small] at (-3.07, -4.5) {$\cdots$};

\node[font=\small, inner sep=3pt] (dotsL) at (-4.5, -4.45) {$\dots$};
\node[qmeas] (M2N) at (-4.8, -5.55) {$\PiA^{x, \ta_{2N-1}}$};
\draw[->] (M2L.south) -- (dotsL);
\draw[->] (dotsL) -- (M2N.north);

\node[boxnode] (B2N) at (-6.1, -7.2) {$\mathrm{NS}_{i_{2N}}$};
\draw[->] (M2N.south) -- node[elbl, pos=0.5] {$(i_{2N}, u_{2N})$} (B2N.north);
\foreach \x in {-4.40, -4.05, -3.30} {
    \draw[branch] (M2N.south) -- (\x, -6.65);
    \draw[dotted, thick, black!65] (\x, -6.65) -- (\x, -7.2);
}
\node[font=\small] at (-3.67, -6.8) {$\cdots$};

\node[povm] (F) at (-7.4, -8.85) {$\FA^{x, \ta}$};
\draw[->] (B2N.south) -- node[elbl, pos=0.5] {$\alpha_{i_{2N}}$} (F.north);
\foreach \x in {-5.70, -5.35, -4.60} {
    \draw[branch] (B2N.south) -- (\x, -8.3);
    \draw[dotted, thick, black!65] (\x, -8.3) -- (\x, -8.85);
}
\node[font=\small] at (-4.97, -8.45) {$\cdots$};

\draw[->] (F.south) -- (-8.1, -10.0) node[outlbl] {$a$};
\draw[->] (F.south) -- (-6.7, -10.0) node[outlbl] {$a'$};

\def\tx{-13}
\node[tlbl] at (\tx, 0)     {$\ta_0 = ()$};
\node[tlbl] at (\tx, -2.45) {$\ta_1 = \ta_0 \circ (i_1, u_1, \alpha_{i_1})$};
\node[tlbl] at (\tx, -4.9)  {$\ta_{2N-1} = \ta_{2N-2} \circ (i_{2N-1}, u_{2N-1}, \alpha_{i_{2N-1}})$};
\node[tlbl] at (\tx, -8.05) {$\ta = \ta_{2N-1} \circ (i_{2N}, u_{2N}, \alpha_{i_{2N}})$};

\end{tikzpicture}
    \caption{Tree representation of Alice's strategy. The left-hand column displays the transcript updates corresponding to the leftmost path of the tree.}
    \label{fig:tree_strat}
\end{figure}
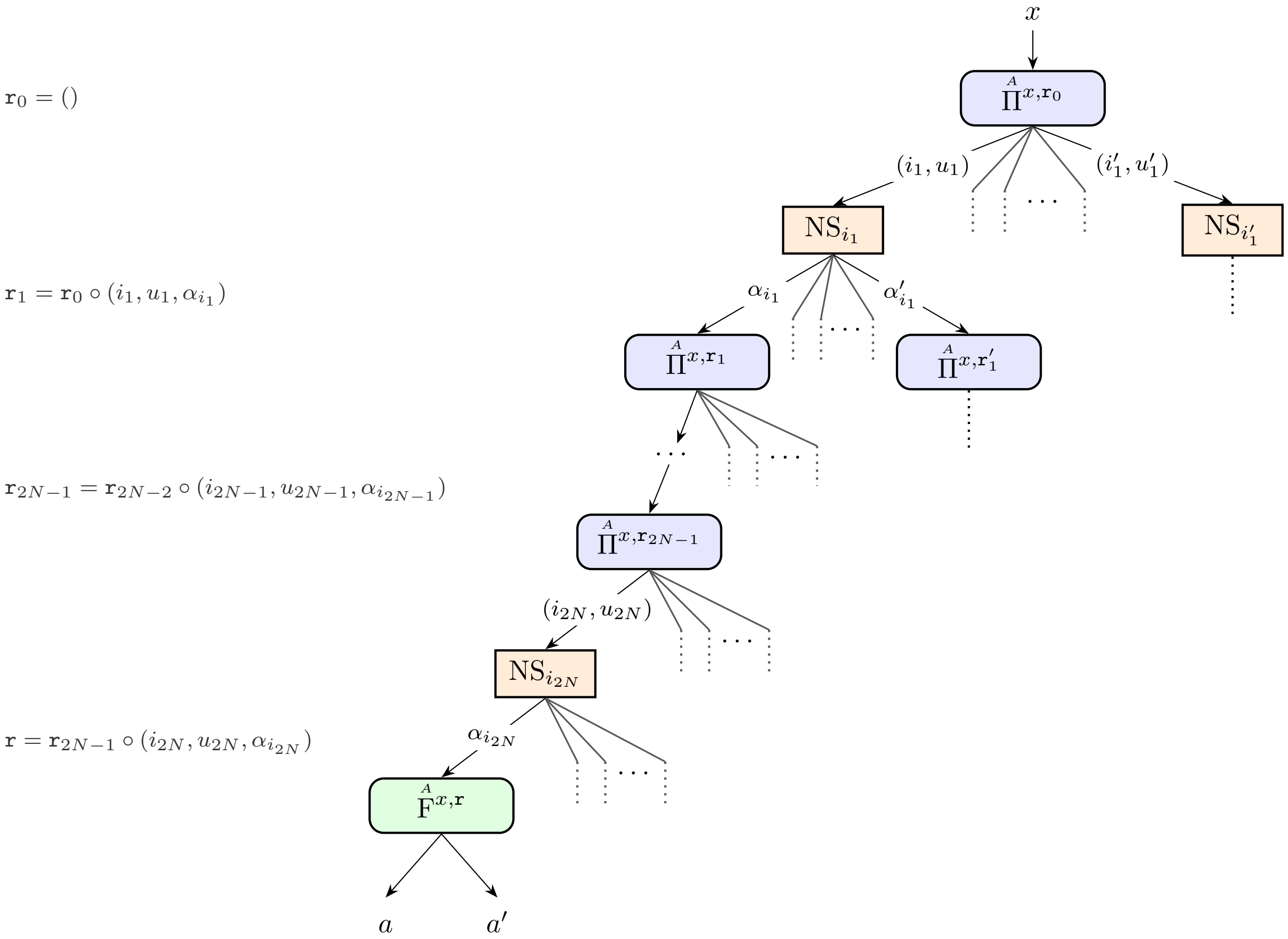

\section{Intermediate Results 
}
\label{sec:lemmas}

As in the proofs of Refs.~\cite{chao2017,bierhorst_ruling_2021}, we assume throughout that Charlie uses all of his resources first, followed by Alice, and then Bob. We can do this because the resources are NS, and if different orderings could yield different winning probabilities, then the players may be able to detect this, which would allow signalling~\cite{barrett_nonlocal_2005}.
\subsection{Replacing NS Boxes with Fixed Values}
Since Charlie uses all of his resources first, he is always the first to use his share 
of the \nss. By the no-signalling principle, the probability that he obtains a given outcome from any of his boxes is determined by the
marginal distribution for that box.
Consider, for example, a box that he happens to share with Alice.
When given inputs $w$ and $u$ by Charlie and Alice, respectively, the box produces outputs $\gamma$ and $\alpha$ according to the NS distribution $\Pr[\mathscr{G} =\gamma, \mathscr{A} = \alpha|W=w, U=u]$. This distribution can be factored as
\begin{align}
    &\Pr[\mathscr{G} =\gamma, \mathscr{A} = \alpha|W=w, U=u] \\
    &= \Pr[\mathscr{G} =\gamma|W=w, U=u]\cdot \Pr[\mathscr{A} = \alpha|\mathscr{G} =\gamma, W=w, U=u] \\
    &=\Pr[\mathscr{G} =\gamma| W=w]\cdot \Pr[\mathscr{A} = \alpha|\mathscr{G} =\gamma, W=w, U=u]\,,
\end{align}
where the second equality follows from the no-signalling property.
Charlie using the \ns first can then be interpreted as follows. The probability that he obtains a given outcome from the box is determined by his marginal distribution for that box. Since Alice uses the box after Charlie, her outcome is then sampled from the corresponding conditional distribution, so that the joint probability of their outcomes respects the box’s joint distribution.

The same holds for Alice when she queries an Alice-Bob \ns. Since we assume that Bob has not yet used his share 
of these boxes, the probability that Alice obtains a given set of outcomes is determined by her marginal distributions for these boxes.
Consider questions in the CHSH$+1$ game for which $X=0$ and $Z=0$. In these cases, acceptance only depends on Alice's and Charlie's final outputs, whereas Bob's output is ignored by the referee.
In the following, we show that Alice's outcomes from the Alice-Bob \nss are no more useful to her and Charlie for these questions than if she were to replace their outputs with local randomness.
She can then choose the outcomes for these boxes that result in the best probability of answering these questions correctly. This is what we mean when we say that Alice replaces her Alice-Bob \ns outcomes with fixed values.

Lemma~\ref{lem:replace}, stated below, applies to any strategy $S$ for the CHSH$+1$ game in which each player's strategy has the form shown in Box~\ref{box:strat}. It shows that there exists
an alternative strategy $S'$ in which all players behave exactly as in $S$,
except Alice on input $X=0$, who ignores the \nss she shares with Bob in such a way that their probability of winning on inputs $X=0, Y\in \{0, 1\}, Z=0$ does not decrease.
Of course, doing so may affect their probability of winning on other questions, specifically on inputs $X=0, Y\in \{0, 1\}, Z=1$, for which Alice and Bob must output equal values.
Corollary~\ref{cor:factoring} uses this fact to derive a lower bound on the losing probability of the strategy $S$ in the CHSH$+1$ game that depends only 
on the strategy $S'$. This is then used in the proof of our main result. We provide formal proofs for both of these results in Appendices~\ref{app:replace}~and~\ref{app:factoring}, respectively.
\begin{lemma}
\label{lem:replace}
    For any strategy $S$ for the CHSH$+1$ game between Alice, Bob and Charlie in which each player's strategy has the form shown in Box~\ref{box:strat}, there exists a strategy $S'$ in which all players behave exactly as in $S$, except that Alice does not use the \nss she shares with Bob on input $X=0$.
    Moreover,
    \begin{equation}
        \Pr_{S}[A=C|X=0, Z=0]\leq \Pr_{S'}[A=C|X=0, Z=0]\,.
    \end{equation}
\end{lemma}
\begin{corollary}
\label{cor:factoring}
    For any strategy $S$ for the CHSH$+1$ game between Alice, Bob and Charlie in which each player's strategy has the form shown in Box~\ref{box:strat}, there exists a strategy $S'$ in which all players behave exactly as in $S$, except that Alice does not use the \nss she shares with Bob on input $X=0$.
    Moreover,
    \begin{align}
    \label{eqn:cor_factoring}
        \Pr_{S}&[\textnormal{Lose CHSH\text{$+1$}}]\nonumber\\
        &\geq \frac{1}{8}\Bigg(\sum_{c \in \{0, 1\}}\Pr_{S'}[C=c|Z=1]\Big(\Pr_{S'}[A\oplus B = 1|001, C=c]+\Pr_{S'}[A\oplus B =1|011, C=c]\nonumber\\
        &\phantom{\frac{1}{8}\Bigg(\sum_{c \in \{0, 1\}}\Pr_{S'}[C=c|Z}\, + \Pr_{S'}[A\oplus B =c\oplus 1|101, C=c]+\Pr_{S'}[A\oplus B =c|111, C=c]\Big)\Bigg) \,.
    \end{align}
\end{corollary}
\noindent The lower bound on the losing probability of the strategy $S$ given 
in Corollary~\ref{cor:factoring} is proportional to the losing probability of the strategy $S'$ in a modified CHSH game between Alice and Bob, in which Charlie's output determines which of two relabellings of the CHSH game they are playing.
We refer to this game as the CHSH mod 
Charlie game (CHSHmodC), which we describe formally in the next section, and use to prove some additional intermediate results.
    
\FloatBarrier
    
\subsection{The CHSH mod Charlie Game}
The purpose of introducing the CHSHmodC game is simply to facilitate the proof of our main results. It uses binary inputs \((x,y,z) \in \{0,1\}^{3}\) and binary outputs \((a,b,c) \in \{0,1\}^{3}\). The rules of the game are as follows: 
\begin{itemize}
    \item On inputs $X=0, Y\in \{0, 1\}, Z=1$, Alice and Bob must output the same value, so they would like that $A=B$. 
    \item On inputs $X=1, Y\in \{0, 1\}, Z=1$, Alice, Bob and Charlie must give outputs that satisfy $A \oplus B \oplus C = Y$.
\end{itemize}
Note that inputs with $Z=0$ never occur, and all the inputs that are given are chosen uniformly at random by the referee. This is summarised in Table~\ref{tab:game_mod_charlie}. For a given strategy $S$ for the CHSHmodC game,
define
\begin{align}
    \Pr_{S}[\textnormal{Lose  CHSH}^{0}] \coloneq \frac{1}{4}\Big(\Pr_{S}[A&\oplus B = 1|001, C=0]+\Pr_{S}[A\oplus B =1|011, C=0] \nonumber\\
    &+\Pr_{S}[A\oplus B =1|101, C=0]+\Pr_{S}[A\oplus B = 0|111, C=0]\Big) \,,\\
    \Pr_{S}[\textnormal{Lose  CHSH}^{1}] \coloneq \frac{1}{4}\Big(\Pr_{S}[A&\oplus B = 1|001, C=1]+\Pr_{S}[A\oplus B =1|011, C=1] \nonumber\\
    &+\Pr_{S}[A\oplus B =0|101, C=1]+\Pr_{S}[A\oplus B = 1|111, C=1]\Big) \,.
\end{align}
Then, the losing probability of the CHSHmodC game is given by
\begin{equation}
     \Pr_{S}[\textnormal{Lose  CHSHmodC}]=\sum_{c \in \{0, 1\}}\Pr_{S}[C = c|Z=1]\Pr_{S}[\textnormal{Lose  CHSH}^{c}] \,.
\end{equation}
For each $c \in \{0,1\}$, the expression $\Pr\limits_{S}[\textnormal{Lose  CHSH}^{c}]$ is the probability, if all players behave according to the strategy $S$, that Alice and Bob lose a standard CHSH game with a relabelling determined by $c$, conditioned on Charlie producing output $c$.
\begin{table}
\renewcommand{\arraystretch}{1.25}
    \centering
    \begin{tabular}{c|c|c}
         Inputs $(x, y, z)$ & $\Pr[x, y,z]$ & Predicate \\\hline
         $(0, 0, 1)$& $\frac{1}{4}$&$a\oplus b = 0$\\
         $(0, 1, 1)$& $\frac{1}{4}$&$a\oplus b = 0$\\
         $(1, 0, 1)$& $\frac{1}{4}$&$a\oplus b  = c$\\
         $(1, 1, 1)$&$\frac{1}{4}$&$a\oplus b  = c\oplus 1$\\
    \end{tabular}
    \caption{A summary of the CHSHmodC game listing the probability that each question is asked and the winning predicates. 
    }
    \label{tab:game_mod_charlie}
\end{table}
As shown in Corollary~\ref{cor:factoring}, for a given strategy $S$ for the CHSH$+1$ game between Alice, Bob and Charlie, there exists a strategy $S'$ in which Alice does not use the NS boxes she shares with Bob on input $X=0$. Moreover, the losing probability of the strategy $S$ in the CHSH$+1$ game has a lower bound proportional to the losing probability of $S'$ in the CHSHmodC game, since (\ref{eqn:cor_factoring}) can be rewritten as
\begin{equation}
    \Pr\limits_{S}[\textnormal{Lose CHSH\text{$+1$}}] \geq \frac{1}{2} \Pr\limits_{S'}[\textnormal{Lose CHSHmodC}]\,.
\end{equation}
In the following, we establish a lower bound for the losing probability of the strategy $S'$ in the CHSHmodC game.

First, in Lemma~\ref{lem:chsh}, we relate the losing probability of strategies for the CHSHmodC game to those for the standard CHSH game. We use Lemma~\ref{lem:chsh} in the proof of Theorem~\ref{thm:converse} as well. We then consider a simpler setting, in Proposition~\ref{prop:sub}, that does not involve Charlie: Alice and Bob are playing the standard CHSH game using Alice-Bob \nss that Alice only uses when $X=1$, along with a bipartite quantum state. We prove that if there exists a perfect strategy for the CHSH game using these resources, then there also exists a perfect strategy for the CHSH game where no player uses the \nss.
This follows from the fact that when $X=0$ and Alice is not using the \nss, then regardless of the outcomes that Bob obtains from the \nss, his final game output must be the same as Alice's. Bob's final output therefore cannot depend on his \nss' outcomes. This allows us to show that there exists an equivalent strategy in which Bob does not use the \nss, which in turn can be used to construct an equivalent strategy in which no player uses the \nss.
Then, using Tsirelson's bound, 
we show in Corollary~\ref{cor:sub} that no perfect strategy can exist for the CHSHmodC game when Alice only uses the \nss on input $X=1$. We provide formal proofs for Lemma~\ref{lem:chsh} and Proposition~\ref{prop:sub} in Appendices~\ref{app:chsh}~and~\ref{app:sub}, respectively.

\begin{lemma}
\label{lem:chsh}
    Suppose that Alice, Bob and Charlie are playing the CHSHmodC game using a tripartite quantum state and any finite set of bipartite \nss.
    For any strategy $S$ using these resources, let $p \in [0,1]$ denote the losing probability of $S$ for the CHSHmodC game. Then, there exists a strategy for the standard CHSH game between Alice and Bob using a bipartite quantum state and the same \nss that Alice and Bob use in $S$ with a losing probability of at most $p$ in the standard CHSH game.

\end{lemma}
\begin{proposition}
\label{prop:sub}
    Suppose that Alice and Bob play the standard CHSH game using a bipartite quantum state, as well as \nss that Alice only uses on input $X=1$, while Bob may use them on any game input.
    If there exists a strategy that achieves a perfect winning probability for the CHSH game using these resources, then there also exists a perfect strategy in which the players only use the bipartite quantum state.
    
\end{proposition}
\begin{corollary}
\label{cor:sub}
    Suppose that Alice, Bob and Charlie are playing the CHSHmodC game using a tripartite quantum state, Alice-Charlie and Bob-Charlie \nss, as well as Alice-Bob \nss that Alice only uses on input $X=1$, while Bob may use them on any game input. Their winning probability is strictly less than $1$.
\end{corollary}
\begin{proof}
    By contradiction, let $S$ be a perfect strategy for the CHSHmodC game using these resources. By Lemma~\ref{lem:chsh}, there then exists a perfect strategy $S'$ for the standard CHSH game between Alice and Bob using a bipartite quantum state and \nss that Alice only uses when $X=1$. By Proposition~\ref{prop:sub}, there then also exists a perfect strategy $S''$ for the standard CHSH game in which Alice and Bob only use the quantum state. Hence, the strategy $S''$ is a quantum strategy that wins the standard CHSH game with probability $1$, which contradicts Tsirelson's bound.
    Therefore, we must have that the winning probability of any strategy using a tripartite quantum state, Alice-Charlie and Bob-Charlie \nss, as well as Alice-Bob \nss that Alice only uses on input $X=1$ for the CHSHmodC game is strictly less than $1$.
\end{proof}

\section{Bounds on Winning Probabilities for the 
CHSH$+1$ Game}
\label{sec:main}

\subsection{Main Results}

We now apply the results from the previous section to obtain our main results, which we state below.

\begin{theorem}
\label{thm:main}
    For the CHSH$+1$ game, let $S$ be a strategy where each player's strategy has the form shown in Box~\ref{box:strat}. In particular, they share a finite number of arbitrary classical \nss between each pair of players and an arbitrary finite-dimensional 
    tripartite quantum state. The winning probability of $S$ is strictly less than $1$.
\end{theorem}
\begin{proof}[Proof of Theorem~\ref{thm:main}]
    Let $S$ be a strategy for the CHSH$+1$ game where each player's strategy has the form shown in Box~\ref{box:strat}. By Corollary~\ref{cor:factoring}, there exists a strategy $S'$ such that on input $X=0$, Alice ignores the \nss she shares with Bob, and 
\begin{align}
        \Pr_{S}&[\textnormal{Lose CHSH\text{$+1$}}] \nonumber\\
        &\geq \frac{1}{8}\Bigg(\sum_{c \in \{0, 1\}}\Pr_{S'}[C=c|Z=1]\Big(\Pr_{S'}[A\oplus B = 1|001, C=c]+\Pr_{S'}[A\oplus B =1|011, C=c]\nonumber\\
        &\phantom{\frac{1}{8}\Bigg(\sum_{c \in \{0, 1\}}\Pr_{S'}[C=c|Z}\, + \Pr_{S'}[A\oplus B =c\oplus 1|101, C=c]+\Pr_{S'}[A\oplus B =c|111, C=c]\Big)\Bigg)\\
    &=\frac{1}{2} \Pr_{S'}[\textnormal{Lose  CHSHmodC}]\,.
\end{align}
    By Corollary~\ref{cor:sub} the losing probability for $S'$ in the CHSHmodC game is strictly greater than $0$, and we conclude that
    \begin{equation}
        \Pr_{S}[\textnormal{Lose CHSH\text{$+1$}}]> 0 \,.
    \end{equation}
\end{proof}
\noindent We apply Theorem~\ref{thm:main} to obtain the following corollary: 
\begin{corollary}
\label{cor:bip}
    A finite number of bipartite classical \nss, together with a tripartite quantum state are insufficient to perfectly simulate all tripartite NS correlations.
\end{corollary}
\begin{proof}
    By Proposition~\ref{prop:correlation}, there exists a tripartite NS resource that wins the CHSH$+1$ game with probability $1$, and by Theorem~\ref{thm:main},  bipartite classical NS boxes, together with a tripartite quantum state cannot 
    achieve this winning probability. The statement of the corollary then follows.
\end{proof}
\noindent We also use the equivalence between classical-quantum \prs and classical \prs together 
with EPR pairs to obtain the following corollary, which we state without a proof. 
\begin{corollary}
\label{cor:main}
    A finite number of classical-quantum \prs, together with a tripartite quantum state are insufficient to perfectly simulate all tripartite NS correlations.
\end{corollary}

\subsection{Optimal Winning Probability for Quantum Strategies}

In this section, we prove a converse showing that the optimal quantum winning probability for the CHSH$+1$ game is the one achieved by the strategy using a single GHZ state, as given in Ref.~\cite{chao2017} (Proposition~5.1 therein).
\begin{theorem}
\label{thm:converse}
    The optimal winning probability for the CHSH$+1$ game when the players only share a finite-dimensional tripartite quantum state is $1-\frac{1}{2}\sin^{2}\left(\frac{\pi}{8}\right)$, which is achievable using a single GHZ state.
\end{theorem}
\begin{proof}
    Let $S$ be a quantum strategy for the CHSH$+1$ game.
    Note that each player's strategy in $S$ can be modelled as the one given in Box~\ref{box:strat}, where the \nss are given arbitrary inputs and their outputs are ignored. Corollary~\ref{cor:factoring} gives a lower bound on the losing probability of $S$ in terms of a strategy $S'$. In this case, $S'$ must be the same as $S$, since it only differs from $S$ in Alice's use of the \nss, which no player uses in either strategy. This gives the following lower bound on the losing probability of $S$
    \begin{align}
       \Pr_{S}&[\textnormal{Lose CHSH\text{$+1$}}]\nonumber\\
        &\geq \frac{1}{8}\Bigg(\sum_{c \in \{0, 1\}}\Pr_{S}[C=c|Z=1]\Big(\Pr_{S}[A\oplus B = 1|001, C=c]+\Pr_{S}[A\oplus B =1|011, C=c]\nonumber\\
        &\phantom{\frac{1}{8}\Bigg(\sum_{c \in \{0, 1\}}\Pr_{S}[C=c|Z}\, + \Pr_{S}[A\oplus B =c\oplus 1|101, C=c]+\Pr_{S}[A\oplus B =c|111, C=c]\Big)\Bigg) \\
        &=\frac{1}{2}\Pr_{S}[\textnormal{Lose  CHSHmodC}]\,.
    \end{align}
    Lemma~\ref{lem:chsh} applies to strategies using a tripartite state paired with any finite set of bipartite \nss, including when the set of \nss is empty, as is the case here. Therefore, the strategy $S$ cannot achieve a lower losing probability for the CHSHmodC game than Tsirelson's bound for the standard CHSH game.
    With this, we obtain the following lower bound
    \begin{align}
        \Pr_{S}[\textnormal{Lose CHSH\text{$+1$}}] &\geq \frac{1}{2}\sin^{2}\left(\frac{\pi}{8}\right) \,,
    \intertext{and therefore}
        \Pr_{S}[\textnormal{Win CHSH\text{$+1$}}] &\leq 1-\frac{1}{2}\sin^{2}\left(\frac{\pi}{8}\right) \,.
    \end{align}
\end{proof}

\section{Conclusion}

We investigated whether the classical limitations of \prs could 
be overcome by allowing them to have quantum outputs, while also granting the players access to tripartite quantum states. By analysing strategies for the CHSH$+1$ game 
involving bipartite classical NS boxes together with tripartite quantum states, which can be used to simulate classical-quantum \prs and tripartite quantum states, we showed in Theorem~\ref{thm:main} that the winning probability of 
these sets of resources is strictly less than $1$. We also showed that perfect success is attainable by a tripartite NS correlation, and our results therefore imply that strategies involving bipartite classical NS boxes together with tripartite quantum states, which include those involving classical-quantum \prs and tripartite quantum states, are insufficient to simulate all tripartite NS correlations. Theorem~\ref{thm:main} also holds for any game that uses the same predicate as the CHSH$+1$ game with a possibly different input distribution, provided that the input distribution shares the same support as the distribution in the CHSH$+1$ game.

We believe that it is possible to show that the winning probability for the CHSH$+1$ game when the players share a tripartite quantum state together with classical \nss cannot exceed the winning probability achievable by a quantum state alone. One approach would be to derive a tighter bound for Corollary~\ref{cor:sub}, rather than just outlawing perfect strategies. As shown in Proposition~\ref{prop:det_strat}, any strategy using a finite number of bipartite classical \nss without a quantum state cannot outperform a local deterministic strategy in the CHSH$+1$ game. While this does not immediately imply that these \nss serve no purpose in the CHSH$+1$ game when combined with a tripartite quantum state, it gives reason to doubt that they could provide any advantage.
    
While the classical-quantum \pr allows for the possibility to perform joint measurements on the outputs of the box, it is equivalent to the combination of a classical \pr and an EPR pair. Despite the evidence that these resources combined can enable tasks beyond what is achievable using either resource alone, they still fall short of simulating the full set of tripartite NS correlations. A direction for future work would be to identify and study a \ns with either quantum inputs, outputs, or both, that does not admit such a decomposition into classical input-output NS boxes and quantum states. Another direction for future work would be to study the case where the players share an infinite number of \nss as well as 
infinite-dimensional quantum states. In the purely quantum setting, it has been demonstrated that there exist correlations attainable by infinite-dimensional quantum states that cannot be perfectly simulated by any finite-dimensional quantum state~\cite{coladangelo2020inherently}. Restricting our analysis to a finite number of \nss and finite-dimensional states was necessary in order to have finite transcripts and well-defined probabilities. Hence, it is not immediately obvious how to generalise our results to the infinite-dimensional case. However, we expect that such strategies can be sufficiently approximated by the finite ones studied in this work.

\section*{Acknowledgements}
We would like to thank the reviewers of the 2026 Theory of Quantum Computation, Communication and Cryptography (TQC) conference for their insightful suggestions and feedback. We would also like to thank Xavier Coiteux-Roy (University of Calgary) for helpful discussions. We acknowledge the support of the Natural Sciences and Engineering Research Council of Canada (NSERC) (ALLRP‑578455‑2022). We also acknowledge the support of the Ministère de l'Enseignement Supérieur du Québec, and the Fonds de recherche du Québec (FRQ).
\newpage
\addcontentsline{toc}{section}{References}

\bibliography{biblio}

@article{beckman2001,
  title = {Causal and localizable quantum operations},
  author = {Beckman, David and Gottesman, Daniel and Nielsen, M. A. and Preskill, John},
  journal = {Physical Review A},
  volume = {64},
  issue = {5},
  pages = {052309},
  numpages = {21},
  year = {2001},
  month = {Oct},
  publisher = {American Physical Society},
  doi = {10.1103/PhysRevA.64.052309},
  url = {https://link.aps.org/doi/10.1103/PhysRevA.64.052309}
}

@article{piani2006,
  title = {Properties of quantum nonsignaling boxes},
  author = {Piani, M. and Horodecki, M. and Horodecki, P. and Horodecki, R.},
  journal = {Physical Review A},
  volume = {74},
  issue = {1},
  pages = {012305},
  numpages = {13},
  year = {2006},
  month = {Jul},
  publisher = {American Physical Society},
  doi = {10.1103/PhysRevA.74.012305},
  url = {https://link.aps.org/doi/10.1103/PhysRevA.74.012305}
}

@article{ferrera2023classicaltoquantum,
  title={Classical-to-quantum non-signalling boxes},
  author={Ferrera, Carolina Moreira and Simmons, Robin and Purcell, James and Collins, Daniel and Popescu, Sandu},
  journal={Quantum},
  volume={8},
  pages={1443},
  year={2024},
  publisher={Verein zur F{\"o}rderung des Open Access Publizierens in den Quantenwissenschaften}
}

@misc{chao2017,
      title={Test to separate quantum theory from non-signaling theories}, 
      author={Rui Chao and Ben W. Reichardt},
      year={2017},
      eprint={1706.02008},
      archivePrefix={arXiv},
      note={arXiv:1706.02008 [quant-ph]}
}

@article{Coiteux_Roy_2021_A,
   title={Any physical theory of nature must be boundlessly multipartite nonlocal},
   volume={104},
   ISSN={2469-9934},
   url={http://dx.doi.org/10.1103/PhysRevA.104.052207},
   DOI={10.1103/physreva.104.052207},
   number={5},
   pages = {052207},
   journal={Physical Review A},
   publisher={American Physical Society (APS)},
   author={Coiteux-Roy, Xavier and Wolfe, Elie and Renou, Marc-Olivier},
   year={2021},
   month=nov }

@article{Clauser_1969,
  title = {Proposed Experiment to Test Local Hidden-Variable Theories},
  author = {Clauser, John F. and Horne, Michael A. and Shimony, Abner and Holt, Richard A.},
  journal = {Physical Review Letters},
  volume = {23},
  issue = {15},
  pages = {880--884},
  numpages = {0},
  year = {1969},
  month = {Oct},
  publisher = {American Physical Society},
  doi = {10.1103/PhysRevLett.23.880},
  url = {https://link.aps.org/doi/10.1103/PhysRevLett.23.880}
}

@article{pan_1998,
  title = {Experimental Entanglement Swapping: Entangling Photons That Never Interacted},
  author = {Pan, Jian-Wei and Bouwmeester, Dik and Weinfurter, Harald and Zeilinger, Anton},
  journal = {Physical Review Letters},
  volume = {80},
  issue = {18},
  pages = {3891--3894},
  numpages = {0},
  year = {1998},
  month = {May},
  publisher = {American Physical Society},
  doi = {10.1103/PhysRevLett.80.3891},
  url = {https://link.aps.org/doi/10.1103/PhysRevLett.80.3891}
}

@article{coladangelo2020inherently,
  title={An inherently infinite-dimensional quantum correlation},
  author={Coladangelo, Andrea and Stark, Jalex},
  journal={Nature Communications},
  volume={11},
  number={1},
  pages={3335},
  year={2020},
  publisher={Nature Publishing Group UK London}
}

@article{barrett_nonlocal_2005,
	title = {Nonlocal correlations as an information-theoretic resource},
	volume = {71},
	copyright = {http://link.aps.org/licenses/aps-default-license},
	issn = {1050-2947, 1094-1622},
	url = {https://link.aps.org/doi/10.1103/PhysRevA.71.022101},
	doi = {10.1103/PhysRevA.71.022101},
	language = {en},
	number = {2},
	urldate = {2024-07-31},
	journal = {Physical Review A},
	author = {Barrett, Jonathan and Linden, Noah and Massar, Serge and Pironio, Stefano and Popescu, Sandu and Roberts, David},
	month = feb,
	year = {2005},
	pages = {022101},
}

@article{forster_bipartite_2011,
	title = {Bipartite units of nonlocality},
	volume = {84},
	url = {https://link.aps.org/doi/10.1103/PhysRevA.84.042112},
	doi = {10.1103/PhysRevA.84.042112},
	pages = {042112},
	number = {4},
	journal = {Physical Review A},
	author = {Forster, Manuel and Wolf, Stefan},
	urldate = {2024-06-21},
	date = {2011-10-12},
    year = {2011},
}

@article{barrett_popescu-rohrlich_2005,
	title = {Popescu-{Rohrlich} Correlations as a Unit of Nonlocality},
	volume = {95},
	rights = {http://link.aps.org/licenses/aps-default-license},
	issn = {0031-9007, 1079-7114},
	url = {https://link.aps.org/doi/10.1103/PhysRevLett.95.140401},
	doi = {10.1103/PhysRevLett.95.140401},
	pages = {140401},
	number = {14},
	journal = {Physical Review Letters},
	author = {Barrett, Jonathan and Pironio, Stefano},
	urldate = {2024-07-18},
	date = {2005-09-29},
	langid = {english},
    year = {2005},
}

@article{bierhorst_ruling_2021,
	title = {Ruling out bipartite nonsignaling nonlocal models for tripartite correlations},
	volume = {104},
	url = {https://link.aps.org/doi/10.1103/PhysRevA.104.012210},
	doi = {10.1103/PhysRevA.104.012210},
	number = {1},
	urldate = {2024-08-06},
	journal = {Physical Review A},
	author = {Bierhorst, Peter},
	month = jul,
	year = {2021},
	pages = {012210},
}

@article{skrzypczyk_2009,
  title = {Emergence of Quantum Correlations from Nonlocality Swapping},
  author = {Skrzypczyk, Paul and Brunner, Nicolas and Popescu, Sandu},
  journal = {Physical Review Letters},
  volume = {102},
  issue = {11},
  pages = {110402},
  numpages = {4},
  year = {2009},
  month = {Mar},
  publisher = {American Physical Society},
  doi = {10.1103/PhysRevLett.102.110402},
  url = {https://link.aps.org/doi/10.1103/PhysRevLett.102.110402}
}

@article{short_2010,
title = "Strong nonlocality: a trade-off between states and measurements",
author = "Short, {Anthony J.} and Jonathan Barrett",
year = "2010",
month = mar,
day = "19",
doi = "10.1088/1367-2630/12/3/033034",
language = "English",
volume = "12",
pages = "033034",
journal = "New Journal of Physics",
issn = "1367-2630",
publisher = "IOP Publishing",
}

@misc{vandam2005implausibleconsequencessuperstrongnonlocality,
      title={Implausible Consequences of Superstrong Nonlocality}, 
      author={Wim van Dam},
      year={2005},
      eprint={quant-ph/0501159},
      archivePrefix={arXiv},
      primaryClass={quant-ph},
      url={https://arxiv.org/abs/quant-ph/0501159},
      note={arXiv:quant-ph/0501159 [quant-ph]}
}

@article{broadbent_popescu-rohrlich_2016,
	title = {Popescu-{Rohrlich} correlations imply efficient instantaneous nonlocal quantum computation},
	volume = {94},
	copyright = {http://link.aps.org/licenses/aps-default-license},
	issn = {2469-9926, 2469-9934},
	url = {https://link.aps.org/doi/10.1103/PhysRevA.94.022318},
	doi = {10.1103/PhysRevA.94.022318},
	language = {en},
	number = {2},
	urldate = {2025-06-11},
	journal = {Physical Review A},
	author = {Broadbent, Anne},
	month = aug,
	year = {2016},
	pages = {022318},
}

@article{bell1964einstein,
  title={On the {Einstein Podolsky Rosen} Paradox},
  author={Bell, J. S.},
  journal={Physics Physique Fizika},
  volume={1},
  number={3},
  pages={195--200},
  year={1964},
  publisher={International Journal of Theoretical Physics}
}

@article{Popescu1994QuantumNA,
  title={Quantum nonlocality as an axiom},
  author={Sandu Popescu and Daniel Rohrlich},
  journal={Foundations of Physics},
  year={1994},
  volume={24},
  pages={379-385},
  url={https://api.semanticscholar.org/CorpusID:120333148}
}

@book{nielsen2010quantum,
  title     = {Quantum Computation and Quantum Information},
  author    = {Michael A. Nielsen and Isaac L. Chuang},
  year      = {2010},
  publisher = {Cambridge University Press},
  edition   = {10th},
}

@article{einstein1935can,
  title={Can Quantum-Mechanical Description of Physical Reality Be Considered Complete?},
  author={Einstein, A. and Podolsky, B. and Rosen, N.},
  journal={Physical Review},
  volume={47},
  number={10},
  pages={777--780},
  year={1935},
  publisher={APS}
}

@article{cirelson1980quantum,
  title={Quantum generalizations of {Bell}'s inequality},
  author={Cirel'son, B. S.},
  journal={Letters in Mathematical Physics},
  volume={4},
  number={2},
  pages={93--100},
  year={1980},
  publisher={Springer}
}

@article{short2006,
  title = {Entanglement swapping for generalized nonlocal correlations},
  author = {Short, A. J. and Popescu, S. and Gisin, N.},
  journal = {Physical Review A},
  volume = {73},
  issue = {1},
  pages = {012101},
  numpages = {9},
  year = {2006},
  month = {Jan},
  publisher = {American Physical Society},
  doi = {10.1103/PhysRevA.73.012101},
  url = {https://link.aps.org/doi/10.1103/PhysRevA.73.012101}
}

@article{Dupuis_2007,
   title={No nonlocal box is universal},
   volume={48},
   ISSN={1089-7658},
   url={http://dx.doi.org/10.1063/1.2767538},
   DOI={10.1063/1.2767538},
   number={8},
   journal={Journal of Mathematical Physics},
   publisher={AIP Publishing},
   pages = {082107},
   author={Dupuis, Frédéric and Gisin, Nicolas and Hasidim, Avinatan and Méthot, André Allan and Pilpel, Haran},
   year={2007},
   month=aug }

@article{ligez_2026,
author = {Gilles Brassard  and Xavier Coiteux-Roy  and Rémi Ligez },
title = {On the power of multipartite entanglement for pseudotelepathy},
journal = {Proceedings of the National Academy of Sciences},
volume = {123},
number = {39},
pages = {e2607361123},
year = {2026},
doi = {10.1073/pnas.2607361123},
URL = {https://www.pnas.org/doi/abs/10.1073/pnas.2607361123},
eprint = {https://www.pnas.org/doi/pdf/10.1073/pnas.2607361123}
}

@incollection{greenberger1989,
  title={Going beyond {Bell}’s theorem},
  author={Greenberger, Daniel M and Horne, Michael A and Zeilinger, Anton},
  booktitle={Bell’s theorem, quantum theory and conceptions of the universe},
  pages={69--72},
  year={1989},
  publisher={Springer}
}

@article{naimark1943representation,
  title={On a representation of additive operator set functions},
  author={Naimark, Mark A},
  journal={Dokl. Akad. Nauk SSSR},
  volume={41},
  number={9},
  pages={373--375},
  year={1943}
}
\bibliographystyle{ieeetr}
\newpage
\phantomsection
\addcontentsline{toc}{section}{Appendices}

\addtocontents{toc}{\protect\setcounter{tocdepth}{0}}

\appendix
\setcounter{lemma}{0}
\setcounter{corollary}{0}
\setcounter{proposition}{0}
\section{Additional Notation and Formalism}
\label{app:notation}
\begin{table}[H]
\renewcommand{\arraystretch}{1.5}
\begin{tabular}{ c|c|c|l }
        {Alice}&{Bob} &{Charlie} & {Meaning} \\\hline\hline
        $X$&$Y$&$Z$ &Random variable associated with the game input. \\
        $x$&$y$&$z$ &Game input. \\
        $\ta^{-}_{n}$&$\tb^{-}_{n}$&$\tc^{-}_{n}$&\makecell[l]{Transcript of resource outcomes after $n$ measurements,\\ right before the use of the $n^{\text{th}}$ \ns.}\\
        $\Ta_{n}^{-}$&$\Tb_{n}^{-}$&$\Tc_{n}^{-}$&\makecell[l]{Random variable associated with the transcript of resource outcomes\\ after $n$ measurements, right before the use of the $n^{\text{th}}$ \ns.}\\
        $\ta_{ n}$&$\tb_{ n}$&$\tc_{ n}$&Transcript of resource outcomes after $n$ \ns uses.\\
        $\Ta_{n}$&$\Tb_{n}$&$\Tc_{n}$&\makecell[l]{Random variable associated with the transcript of resource outcomes\\after $n$ \ns uses.}\\
        $\PiA^{x,\ta_{n-1}}$& $\PiB^{y,\tb_{n-1}}$&$\PiC^{z,\tc_{n-1}}$&$n^{\text{th}}$ projective quantum measurement.\\
        $(i_n,u_n)$ & $(j_n,v_n)$ &$(k_n,w_n)$ &Output of the 
        $n^{\text{th}}$ quantum measurement.\\
        $I_n$ & $J_n$ &$K_n$ &\makecell[l]{Random variable for the \ns index  obtained from the \\
        $n^{\text{th}}$ quantum measurement.}\\
        $U_n$ & $V_n$ &$W_n$ &\makecell[l]{Random variable for the \ns input obtained\\from the 
        $n^{\text{th}}$ quantum measurement.}\\
        $\mathcal{I}(\ta_{ n})$ &$\mathcal{J}(\tb_{ n})$ &$\mathcal{K}(\tc_{ n})$ &Unused \ns indices after $n$ measurements and \ns uses. \\
        $\mathcal{U}_{i_{n}}$ & $\mathcal{V}_{j_{n}}$ &$\mathcal{W}_{k_{n}}$ &Set of possible inputs of
        the $n^{\text{th}}$ \ns used.\\
        $\alpha_{i_{n}}$ & $\beta_{j_{n}}$ &$\gamma_{k_{n}}$ &Output of 
        the $n^{\text{th}}$ \ns used. \\
         $\mathscr{A}_{i_{n}}$ & $\mathscr{B}_{j_{n}}$ &$\mathscr{G}_{k_{n}}$&Random variable for the output of 
        the $n^{\text{th}}$ \ns used. \\
        $\mathcal{A}_{i_{n}}$ & $\mathcal{B}_{j_{n}}$ &$\Gamma_{k_{n}}$ &Set of possible outputs of 
        the $n^{\text{th}}$ \ns used.\\
        $\QA^{x,\ta^{-}_{n}}$&$\QB^{y,\tb^{-}_{n}}$&$\QC^{z,\tc^{-}_{n}}$&\makecell[l]{Product of projectors applied consistent with the transcript after $n$\\ measurements.}\\
        $\ta$&$\tb$&$\tc$&Complete transcript of resource outcomes.\\
        $\Ta$&$\Tb$&$\Tc$&\makecell[l]{Random variable associated with the complete transcript \\of resource outcomes.}\\
        $\taset$&$\tbset$&$\tcset$&Set of all possible complete transcripts of resource outcomes.\\
        $\FA^{x,\ta}$ &$\FB^{y, \tb}$ &$\FC^{z, \tc}$ &POVM used to generate the final game output.\\
        $A$ &$B$ &$C$ &Random variable associated with the final observed output.\\
        $a$ &$b$ &$c$ &Final observed output.
    \end{tabular}
    \caption{Variables used in each player's strategy. 
    }
    \label{tab:random_var_alice}
\end{table}
In this section we give an expression for the joint probability on the players' final outcomes where each player's strategy is as described in Box~\ref{box:strat}. Fix a strategy $S$, and assume Charlie uses all of his resources first, then Alice, then Bob. We can do this because the resources are NS, and if different orderings could yield different winning probabilities, then the players may be able to detect this, which would allow signalling~\cite{barrett_nonlocal_2005}. To simplify the notation in what follows, we write
\begin{equation}
    \ta^{-}_{ n} = \left( (i_1,u_1,\alpha_{i_{1}}), \hdots, (i_{n-1},u_{n-1},\alpha_{i_{n-1}}) , (i_n,u_n) \right) \,,
\end{equation}
to denote the transcript just before the $n^{\text{th}}$ use of an \ns by Alice. We also write
\begin{align}
    \ta^{-}_{ n}&= \ta_{n-1}\circ (i_n,u_n)\,,\\
\ta_{n} &= \ta^{-}_{ n}\circ \alpha_{i_{n}}.
\end{align}
The random variables associated with the transcripts $\ta^{-}_{ n}$ and $\ta_{n}$ are denoted $\Ta^{-}_{n}$ and $\Ta_{n}$, respectively, and the one associated with the complete transcript $\ta$ is denoted $\Ta$. The set of all possible transcripts $\ta$ that Alice can generate is denoted $\taset$. This generalises to Bob and Charlie's transcripts as well.
We define the product of all the projectors applied consistent with transcript $\ta^{-}_{n}$ as:
\begin{equation}
    \QA^{x,\ta^{-}_{n}} \coloneq \PiA^{x,\ta_{n-1}}_{i_{n},u_{n}} \cdot \PiA^{x,\ta_{n-2}}_{i_{n-1},u_{n-1}} \cdot \hdots \cdot \PiA^{x,\ta_{0}}_{i_{1},u_{1}} \,,
\end{equation}
where $\ta_{0}$ denotes an empty transcript. 
Analogously, for Bob and Charlie, we use $\QB^{y, \tb^{-}_{n}}$ and $\QC^{z, \tc^{-}_{n}}$ to denote the product of all projectors applied consistent with transcripts $\tb^{-}_{n}$ and $\tc^{-}_{n}$, respectively. With this notation, the joint distribution of the players' final outputs is given by
\begin{align}
    &\Pr_{S}[A=a , B=b, C=c \mid X=x , Y=y, Z=z] \\
    &=\sum_{\tc \in \tcset}\sum_{\ta\in\taset} \sum_{\tb\in\tbset} \prod_{\ell=1}^{2N} \Pr[\mathscr{B}_{j_{\ell}}=\beta_{j_{\ell}}|\Tb_{\ell}^{-}=\tb_{\ell}^{-}, \Ta=\ta, \Tc=\tc]\cdot \Pr[\mathscr{A}_{i_{\ell}}=\alpha_{i_{\ell}}|\Ta_{\ell}^{-}=\ta_{\ell}^{-}, \Tc=\tc] \nonumber\\
    &\phantom{AA}\cdot \Pr[\mathscr{G}_{k_{\ell}}=\gamma_{k_{\ell}}|\Tc^{-}_{\ell}=\tc^{-}_{\ell}]\bra{\psi}\!\left( {\QA^{x,\ta^{-}}}^{\dagger}\FA^{x,\ta}_{a}\QA^{x,\ta^{-}} \otimes  {\QB^{y,\tb^{-}}}^{\dagger}\FB^{y,\tb}_{b} \QB^{y,\tb^{-}} \otimes {\QC^{z, \tc^{-}}}^{\dagger}\FC^{z,\tc}_{c}\QC^{z, \tc^{-}} \right) \!\ket{\psi} \,. 
\end{align}

\section{Detailed Proofs}
\subsection{Proof of Lemma~\ref{lem:replace}}
\label{app:replace}
\begin{lemma}
    For any strategy $S$ for the CHSH$+1$ game between Alice, Bob and Charlie in which each player's strategy has the form shown in Box~\ref{box:strat}, there exists a strategy $S'$ in which all players behave exactly as in $S$, except that Alice does not use the \nss she shares with Bob on input $X=0$.
    Moreover,
        \begin{equation}
            \Pr_{S}[A=C|X=0, Z=0]\leq \Pr_{S'}[A=C|X=0, Z=0]\,.
        \end{equation}
\end{lemma}
\begin{proof}
    We assume that each player's strategy is of the form presented in Box~\ref{box:strat}.
    We prove the lemma by induction on the number of 
    Alice-Bob \nss used when $X=0$.\\
    \textbf{Base case:} Let $S^{(N)}$ be the strategy where all players behave exactly as in $S$, including Alice, who uses all $N$ \nss she shares with Bob. Thus, $S^{(N)} = S$, and trivially,
    \begin{equation}
        \Pr_{S}[A=C|X=0, Z=0]\leq \Pr_{S^{(N)}}[A=C|X=0, Z=0]\,.
    \end{equation}
    \textbf{Induction hypothesis:} For $n \in \{0, 1,\hdots,N\}$, there exists a strategy $S^{(n)}$ in which Alice, on input $X=0$, only uses $n$ of the \nss she shares with Bob and still uses all the boxes she shares with Charlie such that 
    \begin{equation}
    \label{eqn:induction_condition}
            \Pr_{S}[A=C|X=0, Z=0]\leq \Pr_{S^{(n)}}[A=C|X=0, Z=0]\,.
        \end{equation}
    More specifically, there exists a set of indices $\mathcal{I}^{(n)}$ of size $N-n$ 
    such that when $X=0$, Alice never uses the Alice-Bob \nss with indices in $\mathcal{I}^{(n)}$, and instead replaces their outcomes with fixed values. If, after the $\ell^{\text{th}}$ quantum measurement, Alice must use an \ns whose index $i_{\ell}$ is in~$\mathcal{I}^{(n)}$, she instead takes the outcome of this box to be the predetermined value $\alpha^{\ta^{-}_{\ell}}_{i_{\ell}}$, which we define below, 
    depending on the transcript $\ta^{-}_{\ell}$ she has generated up until this point. This is summarised in Box~\ref{box:alice_strat}. Bob and Charlie's strategies in $S^{(n)}$ remain the same as in $S$, as well as Alice's on input $X=1$.
    
    We now show for $n \in \{1, \dots, N\}$, that from the 
    strategy $S^{(n)}$ where Alice uses $n$ of the \nss she shares with Bob, we can construct 
    a strategy $S^{(n-1)}$ where Alice only uses $n-1$ Alice-Bob \nss. Let $S^{(n)}$ be a strategy that satisfies the induction hypothesis, and let $m$ be the index of one of the \nss Alice shares with Bob that she still uses in the strategy $S^{(n)}$, and is therefore not in $\mathcal{I}^{(n)}$. We first show that the probability that Alice obtains a given outcome $\alpha_{m}$ from box $m$ is independent of Charlie's transcript $\tc$.

    Consider their probability of winning the game when $X=Y=Z=0$, namely ${\Pr\limits_{S^{(n)}}[A=C|000]}$. By the no-signalling property, this probability is equal to $\Pr\limits_{S^{(n)}}[A=C|X=0, Z=0]$, and consequently is also equal to $\Pr\limits_{S^{(n)}}[A=C|010]$. For the strategy $S^{(n)}$, this probability can be expressed as
    \begin{align}
        \Pr_{S^{(n)}}&[A=C|X=0, Z=0] \nonumber\\
        &=\sum_{\substack{\tc \in \tcset\\
        \ta \in \taset}}\Pr_{S^{(n)}}[\Tc=\tc, \Ta=\ta|X=0, Z=0]\cdot\Pr_{S^{(n)}}[A=C|\Tc=\tc, \Ta=\ta, X=0, Z=0]\\
        &=\sum_{\tc\in\tcset}\Pr_{S^{(n)}}[\Tc=\tc|Z=0]\sum_{\ta\in\taset}\Pr_{S^{(n)}}[\Ta=\ta|\Tc=\tc, X=0, Z=0]\nonumber\\
        &\phantom{AAAAAAAAAAAAAAAAAAAAAAAAAAA}\cdot\Pr_{S^{(n)}}[A=C|\Tc=\tc, \Ta=\ta, X=0, Z=0]\,.
    \end{align}
    Consider one possible transcript $\ta$ that Alice can generate, and suppose $\ell_{m}$ is the position in the transcript where box $m$ is used (i.e.~entry $\ell_{m}$ of $\ta$ is $(m, u_{\ell_{m}}, \alpha_{m})$). Let $\ta^{-}_{\ell_{m}}$ denote the prefix of the transcript up until box $m$ is to be used,
    \begin{equation}
        \ta^{-}_{\ell_{m}}=\left(\left(i_{1}, u_{1}, \alpha_{i_{1}}\right),\left(i_{2}, u_{2}, \alpha_{i_{2}}\right),\dots,\left(m, u_{\ell_{m}}\right)\right)\,,
    \end{equation}
    and let $\ta_{>\ell_{m}}$ be the suffix of the transcript following the use of box $m$,
    \begin{equation}
        \ta_{>\ell_{m}}=\left(\left(i_{(\ell_{m}+1)}, u_{(\ell_{m}+1)}, \alpha_{i_{(\ell_{m}+1)}}\right), \left(i_{(\ell_{m}+2)}, u_{(\ell_{m}+2)}, \alpha_{i_{(\ell_{m}+2)}}\right),\dots,\left(i_{2N}, u_{2N}, \alpha_{i_{2N}}\right)\right) \,.
    \end{equation}
    The transcript $\ta$ can then be written as $\ta=\ta^{-}_{\ell_{m}}\circ \alpha_{m} \circ \ta_{>\ell_{m}}$, which isolates the output of box $m$ in the transcript $\ta$. 
    Following this idea, the set of all possible transcripts Alice can generate, denoted $\mathcal{R}$, can be decomposed into the union of sets that isolate the use of the box $m$. For each possible position $\ell_{m}\in \{1,\dots, 2N\}$, let $\mathcal{R}^{-}_{\ell_{m}}$ denote the set of all possible prefixes of the form of $\ta^{-}_{\ell_{m}}$, where each transcript in $\mathcal{R}^{-}_{\ell_{m}}$ has length $\ell_{m}$ and the final entry is of the form $(m, u_{\ell_{m}})$. Then, for each prefix $\ta^{-}_{\ell_{m}} \in \mathcal{R}^{-}_{\ell_{m}}$ let $\mathcal{R}^{\ta^{-}_{\ell_{m}}}$ denote the set of all possible suffixes of length $2N-\ell_{m}$ that are compatible with $\ta^{-}_{\ell_{m}}$, meaning they do not contain \ns indices that are already in $\ta^{-}_{\ell_{m}}$. When clear from context, we omit explicit random variables and further decompose the above probability as follows.
    \begin{align}
        &\Pr_{S^{(n)}}[A=C|X=0, Z=0] \nonumber\\&=\sum_{\tc\in\tcset}\Pr_{S^{(n)}}[\tc|Z=0]\sum_{\ell_{m}=1}^{2N}\sum_{\ta^{-}_{\ell_{m}}\in \mathcal{R}^{-}_{\ell_{m}}}\Pr_{S^{(n)}}[\ta^{-}_{\ell_{m}}|\tc, X=0, Z=0]\sum_{\alpha_{m}\in \mathcal{A}_{m}}\Pr_{S^{(n)}}[\alpha_{m}|\ta^{-}_{\ell_{m}}, \tc, X=0, Z=0]\nonumber\\
        &\phantom{AA}\sum_{\ta_{>\ell_{m}}\in \mathcal{R}^{\ta^{-}_{\ell_{m}}}}\Pr_{S^{(n)}}[\ta_{>\ell_{m}}|\ta^{-}_{\ell_{m}}\circ\alpha_{m}, \tc, X=0, Z=0] \Pr_{S^{(n)}}[A=C|\tc, \ta^{-}_{\ell_{m}}\circ \alpha_{m}\circ\ta_{>\ell_{m}}, X=0, Z=0] \,.
    \end{align}
    Recall that $\alpha_{m}$ is the output of an \ns shared by Alice and Bob. Therefore, Charlie's influence on the value $\alpha_{m}$ can only be through the input that Alice inputs to the box. We can therefore establish the Markov chain $\tc \rightarrow \ta^{-}_{\ell_{m}} \rightarrow \alpha_{m}$ and conclude that the probability of obtaining $\alpha_{m}$ conditioned on $\ta^{-}_{\ell_{m}}$ is independent of $\tc$. Hence,
   \begin{align}
        &\Pr_{S^{(n)}}[A=C|X=0, Z=0] \nonumber\\&=\sum_{\tc\in\tcset}\Pr_{S^{(n)}}[\tc|Z=0]\sum_{\ell_{m}=1}^{2N}\sum_{\ta^{-}_{\ell_{m}}\in \mathcal{R}^{-}_{\ell_{m}}}\Pr_{S^{(n)}}[\ta^{-}_{\ell_{m}}|\tc, X=0, Z=0]\sum_{\alpha_{m}\in \mathcal{A}_{m}}\Pr_{S^{(n)}}[\alpha_{m}|\ta^{-}_{\ell_{m}}, X=0, Z=0]\nonumber\\
        &\phantom{A}\sum_{\ta_{>\ell_{m}}\in \mathcal{R}^{\ta^{-}_{\ell_{m}}}}\Pr_{S^{(n)}}[\ta_{>\ell_{m}}|\ta^{-}_{\ell_{m}}\circ\alpha_{m}, \tc, X=0, Z=0] \Pr_{S^{(n)}}[A=C|\tc, \ta^{-}_{\ell_{m}}\circ \alpha_{m}\circ\ta_{>\ell_{m}}, X=0, Z=0] \,\\
        &=\sum_{\ell_{m}=1}^{2N}\sum_{\ta^{-}_{\ell_{m}}\in \mathcal{R}^{-}_{\ell_{m}}}\sum_{\alpha_{m}\in \mathcal{A}_{m}}\Pr_{S^{(n)}}[\alpha_{m}|\ta^{-}_{\ell_{m}}, X=0, Z=0]\sum_{\tc\in\tcset}\Pr_{S^{(n)}}[\tc|Z=0]\Pr_{S^{(n)}}[\ta^{-}_{\ell_{m}}|\tc, X=0, Z=0]\nonumber\\
        &\phantom{A}\sum_{\ta_{>\ell_{m}}\in \mathcal{R}^{\ta^{-}_{\ell_{m}}}}\Pr_{S^{(n)}}[\ta_{>\ell_{m}}|\ta^{-}_{\ell_{m}}\circ\alpha_{m}, \tc, X=0, Z=0] \Pr_{S^{(n)}}[A=C|\tc, \ta^{-}_{\ell_{m}}\circ \alpha_{m}\circ\ta_{>\ell_{m}}, X=0, Z=0] \,.
    \end{align}
    For each prefix $\ta^{-}_{\ell_{m}}$ that occurs with nonzero probability, let $\alpha^{\ta^{-}_{\ell_{m}}}_{m}$ be a value of $\alpha_{m} \in \mathcal{A}_{m}$ satisfying $\Pr\limits_{S^{(n)}}[\alpha_{m}|\ta^{-}_{\ell_{m}}, X=0, Z=0] > 0$ that maximises the sum over $\tc$ and $\ta_{>\ell_{m}}$. With this, we obtain the following upper bound
    \begin{align}
        &\Pr_{S^{(n)}}[A=C|X=0, Z=0] \nonumber\\&\leq\sum_{\ell_{m}=1}^{2N}\sum_{\ta^{-}_{\ell_{m}}\in \mathcal{R}^{-}_{\ell_{m}}}\sum_{\alpha_{m}\in \mathcal{A}_{m}}\Pr_{S^{(n)}}[\alpha_{m}|\ta^{-}_{\ell_{m}}, X=0, Z=0]\sum_{\tc\in\tcset}\Pr_{S^{(n)}}[\tc|Z=0]\Pr_{S^{(n)}}[\ta^{-}_{\ell_{m}}|\tc, X=0, Z=0]\nonumber\\
        &\sum_{\ta_{>\ell_{m}}\in \mathcal{R}^{\ta^{-}_{\ell_{m}}}}\Pr_{S^{(n)}}[\ta_{>\ell_{m}}|\ta^{-}_{\ell_{m}}\circ\alpha^{\ta^{-}_{\ell_{m}}}_{m}, \tc, X=0, Z=0] \Pr_{S^{(n)}}[A=C|\tc, \ta^{-}_{\ell_{m}}\circ \alpha^{\ta^{-}_{\ell_{m}}}_{m}\circ\ta_{>\ell_{m}}, X=0, Z=0] \,\\
        &=\sum_{\ell_{m}=1}^{2N}\sum_{\ta^{-}_{\ell_{m}}\in \mathcal{R}^{-}_{\ell_{m}}}\sum_{\tc\in\tcset}\Pr_{S^{(n)}}[\tc|Z=0]\Pr_{S^{(n)}}[\ta^{-}_{\ell_{m}}|\tc, X=0, Z=0]\nonumber\\
        &\sum_{\ta_{>\ell_{m}}\in \mathcal{R}^{\ta^{-}_{\ell_{m}}}}\Pr_{S^{(n)}}[\ta_{>\ell_{m}}|\ta^{-}_{\ell_{m}}\circ\alpha^{\ta^{-}_{\ell_{m}}}_{m}, \tc, X=0, Z=0] \Pr_{S^{(n)}}[A=C|\tc, \ta^{-}_{\ell_{m}}\circ \alpha^{\ta^{-}_{\ell_{m}}}_{m}\circ\ta_{>\ell_{m}}, X=0, Z=0] \,.
    \end{align}
    
    \begin{mybox}
\renewcommand{\figurename}{Box}
\setlength{\fboxsep}{8pt} 
\fbox{
    \begin{minipage}{0.92\textwidth}
        \textbf{Alice's strategy in $S^{(n)}$ on input $X=0$}
        \vspace{0.5em}
        \hrule
        \vspace{0.75em}
        
        \begin{enumerate}
            \item For $\ell \in \{1,\dots, 2N\}$:
            \begin{enumerate}
                \item Perform the quantum measurement $\PiA^{0,\ta_{\ell-1}}$, where $\ta_{0}$ denotes the empty transcript, 
                to obtain outputs $(i_{\ell}, u_{\ell})$. 
                \item Update $\ta^{-}_{\ell} = \ta_{\ell-1}\circ (i_{\ell}, u_{\ell})$.
                \item If $i_{\ell} \not\in \mathcal{I}^{(n)}$: 
                \begin{enumerate}
                    \item Input $u_{\ell}$ into \ns $i_{\ell}$ to obtain 
                    output $\alpha_{i_{\ell}}$.
                \end{enumerate}
                Otherwise:
                \begin{enumerate}
                    \item Look up the predetermined output $\alpha^{\ta^{-}_{\ell}}_{i_{\ell}}$ and set $\alpha_{i_{\ell}} = \alpha^{\ta^{-}_{\ell}}_{i_{\ell}}$.
                \end{enumerate}
                \item Update $\ta_{\ell} = \ta^{-}_{\ell}\circ \alpha_{i_{\ell}}$.
            \end{enumerate}
            \item Apply POVM $\FA^{0,\ta_{2N}}$ to obtain 
            the final output $a$.
        \end{enumerate}
    \end{minipage}
}
\caption{Alice's strategy in $S^{(n)}$ on input $X=0$, using $n$ Alice-Bob \nss.}
\label{box:alice_strat}
\end{mybox}
    
    \noindent Let $S^{(n-1)}$ be the strategy in which Bob and Charlie behave as in $S^{(n)}$ (and hence as in $S$), Alice behaves as in $S^{(n)}$ on input $X=1$, and on input $X=0$ Alice behaves as in $S^{(n)}$ until she must use the \ns with index $m$, at which point she has generated some prefix $\ta^{-}_{\ell_{m}}$. She instead takes the predetermined value $\alpha^{\ta^{-}_{\ell_{m}}}_{m}$ to be the output of that box, and otherwise continues to behave as she would in $S^{(n)}$. On input $X=0$, the strategy $S^{(n-1)}$ therefore has the same form as $S^{(n)}$ described in Box~\ref{box:alice_strat}, with $\mathcal{I}^{(n-1)}=\mathcal{I}^{(n)}\cup\{m\}$, retaining the same predetermined values for all $i_{\ell} \in \mathcal{I}^{(n)}$ and assigning the newly defined value $\alpha^{\ta^{-}_{\ell}}_{m}$ to every prefix $\ta^{-}_{\ell}$ whose $\ell^{\text{th}}$ entry satisfies $i_{\ell} = m$.
    By construction, the probability that $A = C$ in the strategy $S^{(n-1)}$ when $X=0, Y\in \{0, 1\}, Z=0$ is exactly the expression shown above. Therefore, there exists a strategy $S^{(n-1)}$ where Alice does not use the $N-n+1$ \nss in $\mathcal{I}^{(n-1)}$ satisfying
    \begin{equation}
        \Pr_{S^{(n)}}[A=C|X=0, Z=0] \leq \Pr_{S^{(n-1)}}[A=C|X=0, Z=0] \,.
    \end{equation}
    By the induction hypothesis, we have
    \begin{equation}
        \Pr_{S}[A=C|X=0, Z=0] \leq \Pr_{S^{(n-1)}}[A=C|X=0, Z=0]\,.
    \end{equation}
    This concludes the induction argument, and there therefore exists a strategy $S' \coloneq S^{(0)}$, where all players behave exactly as in $S$, except that Alice does not use the \nss she shares with Bob on input $X=0$. Moreover,
    \begin{equation}
        \Pr_{S}[A=C|X=0, Z=0]\leq \Pr_{S'}[A=C|X=0, Z=0]\,.
    \end{equation}
\end{proof}

\subsection{Proof of Corollary~\ref{cor:factoring}}
\label{app:factoring}
\begin{corollary}
    For any strategy $S$ for the CHSH$+1$ game between Alice, Bob and Charlie in which each player's strategy has the form shown in Box~\ref{box:strat}, there exists a strategy $S'$ in which all players behave exactly as in $S$, except that Alice does not use the \nss she shares with Bob on input $X=0$.
    Moreover,
    \begin{align}
        \Pr_{S}&[\textnormal{Lose CHSH\text{$+1$}}]\nonumber\\
        &\geq \frac{1}{8}\Bigg(\sum_{c \in \{0, 1\}}\Pr_{S'}[C=c|Z=1]\Big(\Pr_{S'}[A\oplus B = 1|001, C=c]+\Pr_{S'}[A\oplus B =1|011, C=c]\nonumber\\
        &\phantom{\frac{1}{8}\Bigg(\sum_{c \in \{0, 1\}}\Pr_{S'}[C=c|Z}\, + \Pr_{S'}[A\oplus B =c\oplus 1|101, C=c]+\Pr_{S'}[A\oplus B =c|111, C=c]\Big)\Bigg) \,.
    \end{align}
\end{corollary}
\begin{proof}
    Recall that the losing probability of strategy $S$ in the CHSH$+1$ game is given by
    \begin{align}
        \Pr_{S}[\textnormal{Lose CHSH\text{$+1$}}]=& \frac{1}{8}\bigg(2\Pr_{S}[A\neq C|000]+\Pr_{S}[A\neq B|001]+2\Pr_{S}[A\neq C|010] \nonumber\\
        +&\Pr_{S}[A\neq B|011]+\Pr_{S}[A\oplus B \oplus C = 1|101] +\Pr_{S}[A\oplus B \oplus C = 0|111]\bigg) \,.
    \end{align}
    By Lemma~\ref{lem:replace}, there exists a strategy $S'$ in which all players behave exactly as in $S$ except that Alice does not use the \nss she shares with Bob on input $X=0$, and which satisfies
    \begin{equation}
        \Pr_{S}[A=C|X=0, Z=0]\leq \Pr_{S'}[A=C|X=0, Z=0] \,,
    \end{equation}
    which can be rewritten as
    \begin{equation}
        \Pr_{S}[A\neq C|X=0, Z=0]\geq \Pr_{S'}[A\neq C|X=0, Z=0] \,.
    \end{equation}
    Furthermore, by the no-signalling property,
    \begin{equation}\label{eqn:def_strat_S}
        \Pr_{S}[A\neq C|000] \geq \Pr_{S'}[A\neq C|000] \,.
    \end{equation}
    On the other hand, using the no-signalling property again,
    \begin{equation}
        \Pr_{S'}[A\neq B|001] = \Pr_{S'}[A\neq B|000] \,.
    \end{equation}
    We can deliberately introduce Charlie's output $C$ in the above equation by noticing that if $A \neq B$, then either $A \neq C$ or $B \neq C$, which gives the following, using the union bound,
    \begin{align}
        \Pr_{S'}[A\neq B|001] &\leq \Pr_{S'}[(A\neq C) \lor (B\neq C) |000]\\
        &\leq\Pr_{S'}[A\neq C|000]+\Pr_{S'}[B\neq C|000]\,.
    \end{align}
    Then, we substitute (\ref{eqn:def_strat_S}) to obtain
    \begin{equation}
        \Pr_{S'}[A\neq B|001] \leq \Pr_{S}[A\neq C|000]+\Pr_{S'}[B\neq C|000]\,.
    \end{equation}
    Since Bob and Charlie's strategies in $S'$ are identical to their respective strategies in $S$,
    \begin{equation}
       \Pr_{S'}[A\neq B|001] \leq \Pr_{S}[A\neq C|000]+\Pr_{S}[B\neq C|000]\,.
    \end{equation}
    By the same argument we used earlier to introduce Charlie's output,
    \begin{align}
        \Pr_{S'}[A\neq B|001] & \leq \Pr_{S}[A\neq C|000]+\Pr_{S}[(A\neq B) \lor (A\neq C)|000]\\
        &\leq \Pr_{S}[A\neq C|000]+\Pr_{S}[A\neq B|000]+\Pr_{S}[A\neq C|000]\\
        &=2\Pr_{S}[A\neq C|000]+\Pr_{S}[A\neq B|000]\,. 
    \end{align}
    Finally, using the no-signalling property on the last term, we obtain
    \begin{equation}
        \Pr_{S'}[A\neq B|001] \leq 2\Pr_{S}[A\neq C|000]+\Pr_{S}[A\neq B|001]\,.
    \end{equation}
    An analogous analysis holds for $Y=1$, which yields
    \begin{equation}
        \Pr_{S'}[A\neq B|011] \leq 2\Pr_{S}[A\neq C|010]+\Pr_{S}[A\neq B|011]\,.
    \end{equation}
    Substituting these bounds into the probability of losing the CHSH$+1$ game with strategy $S$ gives the following lower bound.
    \begin{align}
        \Pr_{S}[\textnormal{Lose CHSH\text{$+1$}}]\geq \frac{1}{8}\bigg(\Pr_{S'}[A\neq B&|001]+\Pr_{S'}[A\neq B|011] \nonumber\\
        &+\Pr_{S}[A\oplus B \oplus C = 1|101] +\Pr_{S}[A\oplus B \oplus C = 0|111]\bigg) \,.
    \end{align}
    Since all the players' strategies in $S'$ are identical to their respective strategies in $S$ when $X=1$,
    \begin{align}
        \Pr_{S}[\textnormal{Lose CHSH\text{$+1$}}]\geq \frac{1}{8}\bigg(\Pr_{S'}[A\neq B&|001]+\Pr_{S'}[A\neq B|011] \nonumber\\
        &+\Pr_{S'}[A\oplus B \oplus C = 1|101] +\Pr_{S'}[A\oplus B \oplus C = 0|111] \bigg)\,.
    \end{align}
    By the law of total probability,
    \begin{align}
    \label{eqn:factor_c_start}
        \Pr_{S}[\textnormal{Lose CHSH\text{$+1$}}]\geq \frac{1}{8}\bigg(\sum_{c \in \{0, 1\}}\Big(\Pr_{S'}[&A \oplus B = 1, C=c|001]+\Pr_{S'}[A \oplus B = 1, C=c|011]\Big) \nonumber\\
        &+\Pr_{S'}[A\oplus B \oplus C = 1|101] +\Pr_{S'}[A\oplus B \oplus C = 0|111] \bigg)\,.
    \end{align}
    We expand the last line,
    \begin{align}
        \Pr_{S}[\textnormal{Lose CHSH\text{$+1$}}]\geq \frac{1}{8}\Bigg(&\sum_{c \in \{0, 1\}}\Big(\Pr_{S'}[A \oplus B = 1, C=c|001]+\Pr_{S'}[A \oplus B = 1, C=c|011]\Big) \nonumber\\
        &+\Pr_{S'}[((A\oplus B =1) \land (C = 0))\lor ((A\oplus B =0) \land (C = 1))|101] \nonumber\\
        &+\Pr_{S'}[((A\oplus B =0) \land (C = 0))\lor ((A\oplus B =1) \land (C = 1))|111]\Bigg)\,.
    \end{align}
    We apply the addition law for probability,
    \begin{align}
        \Pr_{S}[\textnormal{Lose CHSH\text{$+1$}}]\geq \frac{1}{8}\Bigg(&\sum_{c \in \{0, 1\}}\Big(\Pr_{S'}[A \oplus B = 1, C=c|001]+\Pr_{S'}[A \oplus B = 1, C=c|011]\Big)\nonumber \\
        &+\Pr_{S'}[(A\oplus B =1) \land (C = 0)|101]+\Pr_{S'}[(A\oplus B =0) \land (C = 1)|101] \nonumber\\
        &+\Pr_{S'}[(A\oplus B =0) \land (C = 0)|111]+\Pr_{S'}[(A\oplus B =1) \land (C = 1)|111]\Bigg)\\
        = \frac{1}{8}\Bigg(&\sum_{c \in \{0, 1\}}\Big(\Pr_{S'}[A \oplus B = 1, C=c|001]+\Pr_{S'}[A \oplus B = 1, C=c|011] \nonumber\\
        &+\Pr_{S'}[A\oplus B =c\oplus 1 , C = c|101]+\Pr_{S'}[A\oplus B =c , C = c|111]\Big)\Bigg)\,.
    \end{align}
    Finally, we apply Bayes' theorem on each term and we use the no-signalling property to factor out the marginals on $C$, 
    \begin{align}
    \label{eqn:factor_c_end}
        \Pr_{S}&[\textnormal{Lose CHSH\text{$+1$}}]\nonumber\\
        &\geq \frac{1}{8}\Bigg(\sum_{c \in \{0, 1\}}\Pr_{S'}[C=c|Z=1]\Big(\Pr_{S'}[A\oplus B = 1|001, C=c]+\Pr_{S'}[A\oplus B =1|011, C=c]\nonumber\\
        &\phantom{\frac{1}{8}\Bigg(\sum_{c \in \{0, 1\}}\Pr_{S'}[C=c|Z}\, + \Pr_{S'}[A\oplus B =c\oplus 1|101, C=c]+\Pr_{S'}[A\oplus B =c|111, C=c]\Big)\Bigg) \,.
    \end{align}
\end{proof}

\subsection{Proof of Lemma~\ref{lem:chsh}}
\label{app:chsh}
\stepcounter{corollary}
\begin{lemma}
    Suppose that Alice, Bob and Charlie are playing the CHSHmodC game using a tripartite quantum state and any finite set of bipartite \nss.
    For any strategy $S$ using these resources, let $p \in [0,1]$ denote the losing probability of $S$ for the CHSHmodC game. Then, there exists a strategy for the standard CHSH game between Alice and Bob using a bipartite quantum state and the same \nss that Alice and Bob use in $S$ with a losing probability of at most $p$ in the standard CHSH game.
\end{lemma}

\begin{proof}
    Let $S$ be a strategy for the CHSHmodC game using these resources with losing probability $p \in [0,1]$.
    Note that Charlie always receives input $Z=1$, so his strategy is always the same and independent of the game inputs. Since the players' strategies are fixed in advance, Alice and Bob always know exactly what Charlie's local operations are.
    Recall that the losing probability of the CHSHmodC game is given by
    \begin{align}
        \Pr_{S}[\textnormal{Lose  CHSHmodC}]&=\sum_{c \in \{0, 1\}}\Pr_{S}[C = c|Z=1]\Pr_{S}[\textnormal{Lose  CHSH}^{c}]\,,
    \end{align}
    where
    \begin{align}
        \Pr_{S}[\textnormal{Lose  CHSH}^{c}]&= \frac{1}{4}\Big(\Pr_{S}[A\oplus B = 1|001, C=c]+\Pr_{S}[A\oplus B =1|011, C=c] \nonumber \\
        &+\Pr_{S}[A\oplus B =1\oplus c|101, C=c]+\Pr_{S}[A\oplus B = c|111, C=c]\Big)\,.
    \end{align} 
    For each $c \in \{0,1\}$, the expression $\Pr\limits_{S}[\textnormal{Lose  CHSH}^{c}]$ is the probability that if all players behave according to the strategy $S$, that Alice and Bob lose a standard CHSH game with a relabelling determined by $c$, conditioned on Charlie producing output $c$.
    For every transcript~$\tc$ on Charlie's side, we write the probability that the players lose the CHSHmodC game given that Charlie obtained transcript $\tc$ and produced his final output $C=c$ as
    \begin{align}
        \Pr_{S}[\textnormal{Lose  CHSH}^{c}|\Tc=\tc]&= \frac{1}{4}\Big(\Pr_{S}[A\oplus B = 1|001, C=c, \Tc=\tc]+\Pr_{S}[A\oplus B =1|011, C=c, \Tc=\tc] \nonumber \\
        &+\Pr_{S}[A\oplus B =1\oplus c|101, C=c, \Tc=\tc]+\Pr_{S}[A\oplus B = c|111, C=c, \Tc=\tc]\Big)\,.
    \end{align}
    
    Consider the following inequality, where we restrict the sums and minimum below to pairs ${(c, \tc) \in \{0, 1\} \times \tcset}$ with $\Pr\limits_{S}[C=c, \Tc=\tc|Z=1] > 0$, of which there is at least one, since the probabilities sum to $1$. We obtain:
\begin{align}
    p &= \Pr_{S}[\textnormal{Lose  CHSHmodC}]\\
    &= \sum_{(c, \tc)} \Pr_{S}[C=c, \Tc=\tc|Z=1]\Pr_{S}\left[\textnormal{Lose  CHSH}^{c}|\Tc=\tc\right]\\
    &\geq \sum_{(c, \tc)} \Pr_{S}[C=c, \Tc=\tc|Z=1] \min_{(c', \tc')} \Pr_{S}\left[\textnormal{Lose  CHSH}^{c'}|\Tc=\tc'\right]\\
    &= \min_{(c', \tc')} \Pr_{S}\left[\textnormal{Lose  CHSH}^{c'}|\Tc=\tc'\right]\,.
\end{align}
Let $(c', \tc')$ be a pair achieving the minimum above, and let $\rho_{AB}^{c', \tc'}$ be the corresponding reduced state on Alice's and Bob's quantum systems after Charlie has used all his resources and produced his final output $c'$ and transcript $\tc'$. In particular,
    \begin{equation}
        \Pr_{S}[\textnormal{Lose  CHSH}^{c'}|\Tc=\tc'] \leq p \,.
    \end{equation}
    The transcript~$\tc'$ contains all the inputs Charlie gave to his \nss, together with the corresponding outputs. Suppose that Alice and Bob each receive a copy of the transcript $\tc'$ and share the state $\rho_{AB}^{c', \tc'}$ to play the CHSH$^{c'}$ game. Let $S'$ be the strategy where Alice and Bob each play as they do in $S$, except when either player needs to use an \ns shared with Charlie. In this case, that player instead looks at the transcript $\tc'$ to determine the input and output Charlie exchanged with the corresponding box, and uses local randomness to sample an output from the appropriate conditional distribution. By construction, this strategy loses with probability $\Pr\limits_{S}[\textnormal{Lose  CHSH}^{c'}|\Tc=\tc']$, which is at most $p$.
\end{proof}

\subsection{Proof of Proposition~\ref{prop:sub}}
\label{app:sub}
\stepcounter{proposition}
\stepcounter{proposition}
\begin{proposition}
    Suppose that Alice and Bob play the standard CHSH game using a bipartite quantum state, as well as \nss that Alice only uses on input $X=1$, while Bob may use them on any game input.
    If there exists a strategy that achieves a perfect winning probability for the CHSH game using these resources, then there also exists a perfect strategy in which the players only use the bipartite quantum state.
\end{proposition}
\begin{proof}
    Let $S$ be a strategy that wins the standard 
    CHSH game with probability $1$ using these resources. When $X=0$, Alice
    applies a single POVM, which we denote by
    \begin{equation}
        \FA^{0} = \left\{\rule{0pt}{2.5ex}\FA^{0}_{a}\right\}_{a \in \{0,1\}} \,,
    \end{equation}
    which determines her final output $a$. Her strategy when $X=1$ and Bob's strategy are as described in Box~\ref{box:strat}. 
    Since Alice and Bob are playing without Charlie, each player only has access to $N$ \nss, as opposed to $2N$ in the original setting studied in this paper, so their transcripts $\ta$ and~$\tb$ only have $N$ entries as opposed to $2N$.
    We keep the subscripts $\ta_{N}$ and $\tb_{N}$ to make this clear, and will use $\taset_{N}$ and $\tbset_{N}$ respectively to denote the sets of all possible transcripts each player can generate. When $X=0$, since Alice does not use the \nss, it is clear that Bob can replace the outcomes he would receive from the \nss by local randomness sampled according to the marginal distributions on his outcomes of the boxes. This reproduces the same distribution over the final game outputs as the strategy $S$ when $X=0$. It remains to be shown that this replacement does not change the distribution over the final game outputs when $X=1$. We proceed by induction on the number of \nss used.\\
    \textbf{Base case:} Let $S^{(N)}$ be the strategy where both players behave exactly as in $S$. Thus,
    \begin{equation}
        \Pr_{S^{(N)}}[A=a,B=b \mid X=x, Y=y] =  \Pr_{S}[A=a,B=b \mid X=x, Y=y] \,.
    \end{equation}
    \textbf{Induction hypothesis:}
    For $n \in \{0, 1,\hdots,N\}$, there exists a strategy $S^{(n)}$ in which Alice plays as she would in the initial strategy $S$, and Bob also follows his initial strategy in $S$, but only for the first $n$ quantum measurements and the first $n$ \ns calls, after which he performs a POVM
    \begin{equation}
        \FB^{y,\tb_{n}}_{n} = \left\{ \FB^{y,\tb_{n}}_{n,b} \right\}_{b \in \{0,1\}} \,.
    \end{equation}
    This strategy produces the same joint probability distribution as the initial strategy $S$, meaning
    \begin{equation}
        \Pr_{S^{(n)}}[A=a,B=b \mid X=x, Y=y] =  \Pr_{S}[A=a,B=b \mid X=x, Y=y] \,.
    \end{equation}
    We now show that for $n \in \{1, \dots, N\}$, given a strategy $S^{(n)}$ that satisfies the induction hypothesis, there exists a strategy $S^{(n-1)}$ satisfying the same properties, but where Bob only performs the first $n-1$ quantum measurements and \ns calls, after which he performs the POVM $\FB^{y,\tb_{n-1}}_{n-1}$. 

    First, we recall the formalism necessary to describe the joint probability of Alice and Bob's final outputs. Let $\ket{\psi}$ denote the bipartite state that Alice and Bob share. We write
    \begin{equation}
        \tb^{-}_{ n} = \left( (j_1,v_1,\beta_{j_{1}}), \hdots, (j_{n-1},v_{n-1},\beta_{j_{n-1}}) , (j_n,v_n) \right)
    \end{equation}
    to denote Bob's transcript after his $n^{\text{th}}$ quantum measurement, just before the $n^{\text{th}}$ use of an \ns, and
    \begin{equation}
        \tb_{n} = \left( (j_1,v_1,\beta_{j_{1}}), \hdots, (j_{n-1},v_{n-1},\beta_{j_{n-1}}) , (j_n,v_n,\beta_{j_{n}}) \right) 
    \end{equation}
    to denote Bob's transcript after the $n^{\text{th}}$ use of an \ns.
    We also write
    \begin{align}
        \tb^{-}_{ n}&= \tb_{n-1}\circ (j_n,v_n)\,,\\
    \tb_{n} &= \tb^{-}_{ n}\circ \beta_{j_{n}}\,.
    \end{align}
    We use $\tbset^{-}_{n}$ and $\tbset_{n}$ to denote the sets of all possible transcripts $\tb^{-}_{ n}$ and $\tb_{n}$, respectively, that Bob can generate.
    We also define the product of all the projectors applied by Alice that are consistent with the transcript $\ta^{-}_{n}$ as
    \begin{align}
        \QA^{x,\ta^{-}_{n}} \coloneq \PiA^{x,\ta_{n-1}}_{i_{n},u_{n}} \cdot \PiA^{x,\ta_{n-2}}_{i_{n-1},u_{n-1}} \cdot \hdots \cdot \PiA^{x,\ta_{0}}_{i_{1},u_{1}} \,,\\
        \intertext{and all the projectors applied by Bob that are consistent with the transcript $\tb^{-}_{n}$ as}
        \QB^{y,\tb^{-}_{n}} \coloneq \PiB^{y,\tb_{n-1}}_{j_{n},v_{n}} \cdot \PiB^{y,\tb_{n-2}}_{j_{n-1},v_{n-1}} \cdot \hdots \cdot \PiB^{y,\tb_{0}}_{j_{1},v_{1}} \,.
    \end{align}
    We take $\ta_{0}=\ta_{0}^{-}$ and $\tb_{0}=\tb_{0}^{-}$ to be empty transcripts, $\QA^{x,\ta_{0}^{-}}=\idt$, and $\QB^{y,\tb_{0}^{-}}=\idt$.
    We assume that Alice uses all her resources first. A direct calculation yields
    \begin{align}
    \label{eqn:prob_x=0}
        \Pr_{S^{(n)}}&[A=a , B=b \mid X=0 , Y=y] \nonumber\\
        &\phantom{AAAAAAAAAA}=\sum_{\tb_{n}\in \tbset_{n}} \prod_{\ell=1}^{n} \Pr[\mathscr{B}_{j_{\ell}}=\beta_{j_{\ell}}|\Tb_{\ell}^{-}=\tb_{\ell}^{-}]\bra{\psi}\!\left( \vphantom{F^A} \FA^{0}_{a}\otimes {\QB^{y,\tb_{n}^{-}}}^{\dagger}\FB^{y,\tb_{n}}_{n,b}\QB^{y,\tb_{n}^{-}} \right)\!\ket{\psi}\,,
    \intertext{and}
    \label{eqn:prob_x=1}
        \Pr_{S^{(n)}}&[A=a , B=b \mid X=1 , Y=y] \nonumber\\
        &=\sum_{\ta_{N}\in\taset_{N} } \sum_{\tb_{n}\in\tbset_{n}} \prod_{\ell=1}^{n}\Pr[\mathscr{B}_{j_{\ell}}=\beta_{j_{\ell}}|\Tb_{\ell}^{-}=\tb_{\ell}^{-}, \Ta_{N}=\ta_{N}]\prod_{\ell=1}^{N} \Pr[\mathscr{A}_{i_{\ell}}=\alpha_{i_{\ell}}|\Ta^{-}_{\ell}=\ta^{-}_{\ell}]\nonumber\\
        &\phantom{AAAAAAAAAAAAAAAAAAAAAA}\bra{\psi}\!\left({\QA^{1,\ta^{-}_{N}}}^{\dagger} \FA^{1,\ta_{N}}_{a} \QA^{1,\ta^{-}_{N}} \otimes {\QB^{y,\tb_{n}^{-}}}^{\dagger}\FB^{y,\tb_{n}}_{n,b}  \QB^{y,\tb_{n}^{-}} \right)\!\ket{\psi} \,.
    \end{align}
    
    \noindent We first prove the following intermediate result.
    \begin{proposition}
    \label{prop:equiv}
        For each game input $y \in \{0,1\}$ and every transcript $\tb_{n}^{-}$ on Bob's side that occurs with nonzero probability in the strategy $S^{(n)}$, consider its last entry $(j_{n}, v_{n})$. This entry indicates that box $j_{n}$ is the $n^{\text{th}}$ \ns used by Bob and that he gives it input $v_{n}$.
        For every pair of possible outputs $\beta_{j_{n}}$ and $\beta_{j_{n}}'$ of box $j_{n}$ that each occur with nonzero probability when Bob inputs $v_{n}$,
        and for every final output $b \in \{0,1\}$, the two unnormalised states obtained after applying $\QB^{y,\tb_{n}^{-}}$ to $\ket{\psi}$, followed by either $\FB^{y,\tb_{n}^{-}\circ\beta_{j_{n}}}_{n,b}$ or $\FB^{y,\tb_{n}^{-}\circ\beta_{j_{n}}'}_{n,b}$, and finally ${\QB^{y,\tb_{n}^{-}}}^{\dagger}$ are identical. Equivalently, 
        \begin{equation}
            \left( \idt \otimes{\QB^{y,\tb_{n}^{-}}}^{\dagger} \FB^{y,\tb_{n}^{-}\circ\beta_{j_{n}}}_{n,b} \QB^{y,\tb_{n}^{-}} \right)\!\ket{\psi} = \left( \idt \otimes {\QB^{y,\tb_{n}^{-}}}^{\dagger}\FB^{y,\tb_{n}^{-}\circ\beta_{j_{n}}'}_{n,b}  \QB^{y,\tb_{n}^{-}} \right)\!\ket{\psi} \,.
        \end{equation}
    \end{proposition}
    \begin{proof}
        By the induction hypothesis, $S^{(n)}$ has the same winning probability as $S$. Since $S$ is a perfect strategy for the CHSH game, for every $b \in \{0,1\}$,
        \begin{equation}
            \Pr_{S^{(n)}}[A= 1-b , B=b \mid X=0 , Y=y]=0\,,
        \end{equation}
        which implies that
        \begin{equation}
            \sum_{\tb_{n}\in\tbset_{n}} \prod_{\ell=1}^{n} \Pr[\mathscr{B}_{j_{\ell}}=\beta_{j_{\ell}}|\Tb_{\ell}^{-}=\tb_{\ell}^{-}]\bra{\psi} \!\left( \vphantom{F^A} \FA^{0}_{1-b}\otimes {\QB^{y,\tb_{n}^{-}}}^{\dagger}\FB^{y,\tb_{n}}_{n,b}\QB^{y,\tb_{n}^{-}} \right) \!\ket{\psi} = 0 \,.
        \end{equation}
        Equivalently, for every transcript $\tb_{n}$ on Bob's side and for every final output $b \in \{0,1\}$,
        \begin{equation}
            \prod_{\ell=1}^{n} \Pr[\mathscr{B}_{j_{\ell}}=\beta_{j_{\ell}}|\Tb_{\ell}^{-}=\tb_{\ell}^{-}]\bra{\psi} \!\left( \vphantom{F^A} \FA^{0}_{1-b}\otimes {\QB^{y,\tb_{n}^{-}}}^{\dagger}\FB^{y,\tb_{n}}_{n,b}\QB^{y,\tb_{n}^{-}} \right) \!\ket{\psi} = 0 \,.
        \end{equation}
        Thus, for every transcript $\tb_{n}$ satisfying $\prod\limits_{\ell=1}^{n} \Pr[\mathscr{B}_{j_{\ell}}=\beta_{j_{\ell}}|\Tb_{\ell}^{-}=\tb_{\ell}^{-}]>0$,
        \begin{equation}
           \bra{\psi} \!\left( \vphantom{F^A} \FA^{0}_{1-b}\otimes {\QB^{y,\tb_{n}^{-}}}^{\dagger}\FB^{y,\tb_{n}}_{n,b}\QB^{y,\tb_{n}^{-}} \right) \!\ket{\psi} = 0 \,.
        \end{equation}
        In general, for every positive operator $\mathcal{O}$ and every state $\ket{\phi}$,
        \begin{equation}
            \bra{\phi}\mathcal{O}\ket{\phi} = 0 \iff \mathcal{O}\ket{\phi} = 0 \,,
        \end{equation}
        which implies that for every transcript $\tb_{n}$ satisfying $\prod\limits_{\ell=1}^{n} \Pr[\mathscr{B}_{j_{\ell}}=\beta_{j_{\ell}}|\Tb_{\ell}^{-}=\tb_{\ell}^{-}]>0$,
        \begin{equation}
            \left( \vphantom{F^A} \FA^{0}_{1-b}\otimes {\QB^{y,\tb_{n}^{-}}}^{\dagger}\FB^{y,\tb_{n}}_{n,b}\QB^{y,\tb_{n}^{-}} \right) \!\ket{\psi} = 0 \,.
        \end{equation}
        Equivalently,
        \begin{equation}
            \left( \vphantom{F^A} \FA^{0}_{b}\otimes {\QB^{y,\tb_{n}^{-}}}^{\dagger}\FB^{y,\tb_{n}}_{n,1-b}\QB^{y,\tb_{n}^{-}} \right) \!\ket{\psi} = 0 \,.
        \end{equation}
        Therefore, for every transcript $\tb_{n}$ satisfying $\prod\limits_{\ell=1}^{n} \Pr[\mathscr{B}_{j_{\ell}}=\beta_{j_{\ell}}|\Tb_{\ell}^{-}=\tb_{\ell}^{-}]>0$ and for every $b \in \{0,1\}$,
        {\allowdisplaybreaks\begin{flalign}
            \left( \idt \otimes {\QB^{y,\tb_{n}^{-}}}^{\dagger}\FB^{y,\tb_{n}}_{n,b} \QB^{y,\tb_{n}^{-}} \right) \!\ket{\psi} \!&=\! \left( \left(\FA^{0}_{b} + \FA^{0}_{1-b} \right) \otimes {\QB^{y,\tb_{n}^{-}}}^{\dagger}\FB^{y,\tb_{n}}_{n,b} \QB^{y,\tb_{n}^{-}} \right) \!\ket{\psi}&&\\
            &=\! \left( \FA^{0}_{b}  \otimes {\QB^{y,\tb_{n}^{-}}}^{\dagger}\FB^{y,\tb_{n}}_{n,b} \QB^{y,\tb_{n}^{-}} \right) \!\ket{\psi} + \!\left( \FA^{0}_{1-b}  \otimes {\QB^{y,\tb_{n}^{-}}}^{\dagger}\FB^{y,\tb_{n}}_{n,b} \QB^{y,\tb_{n}^{-}} \right) \!\ket{\psi}&&\\
            &=\! \left( \FA^{0}_{b}  \otimes {\QB^{y,\tb_{n}^{-}}}^{\dagger}\FB^{y,\tb_{n}}_{n,b} \QB^{y,\tb_{n}^{-}} \right) \!\ket{\psi}&&\\
            &=\! \left( \FA^{0}_{b}  \otimes {\QB^{y,\tb_{n}^{-}}}^{\dagger}\FB^{y,\tb_{n}}_{n,b} \QB^{y,\tb_{n}^{-}} \right) \!\ket{\psi} + \!\left( \FA^{0}_{b}  \otimes {\QB^{y,\tb_{n}^{-}}}^{\dagger}\FB^{y,\tb_{n}}_{n,1-b} \QB^{y,\tb_{n}^{-}} \right) \!\ket{\psi}&&\\
            &=\! \left( \FA^{0}_{b}  \otimes {\QB^{y,\tb_{n}^{-}}}^{\dagger}\left(\FB^{y,\tb_{n}}_{n,b} + \FB^{y,\tb_{n}}_{n,1-b} \right) \QB^{y,\tb_{n}^{-}} \right) \!\ket{\psi}&&\\
            &=\! \left( \FA^{0}_{b}  \otimes {\QB^{y,\tb_{n}^{-}}}^{\dagger}\idt  \QB^{y,\tb_{n}^{-}} \right) \!\ket{\psi}&&\\
            &=\! \left( \FA^{0}_{b}  \otimes {\QB^{y,\tb_{n}^{-}}}^{\dagger}  \QB^{y,\tb_{n}^{-}} \right) \!\ket{\psi}\,.&&
        \end{flalign}}
        The right-hand side does not depend on the output of the last \ns used, $\beta_{j_{n}}$. Therefore, for every transcript $\tb_{n}^{-}$ that occurs with nonzero probability in the strategy $S^{(n)}$ and for every $\beta_{j_{n}}, \beta_{j_{n}}' \in \mathcal{B}_{j_{n}}$ satisfying $\Pr[\mathscr{B}_{j_{n}}=\beta_{j_{n}}|\Tb_{n}^{-}=\tb_{n}^{-}]>0$ and $\Pr[\mathscr{B}_{j_{n}}=\beta_{j_{n}}'|\Tb_{n}^{-}=\tb_{n}^{-}]>0$, we conclude that 
        \begin{equation}
            \left( \idt \otimes{\QB^{y,\tb_{n}^{-}}}^{\dagger} \FB^{y,\tb_{n}^{-}\circ\beta_{j_{n}}}_{n,b} \QB^{y,\tb_{n}^{-}} \right)\!\ket{\psi} = \left( \idt \otimes {\QB^{y,\tb_{n}^{-}}}^{\dagger}\FB^{y,\tb_{n}^{-}\circ\beta_{j_{n}}'}_{n,b}  \QB^{y,\tb_{n}^{-}} \right)\!\ket{\psi} \,.
        \end{equation}
    \end{proof}
   
    \noindent Recall from (\ref{eqn:prob_x=1}) that, when $X=1$, the distribution of the final outputs in strategy $S^{(n)}$ is given by
    \begin{align}
        \Pr_{S^{(n)}}&[A=a , B=b \mid X=1 , Y=y]\nonumber\\
        &=\sum_{\ta_{N}\in\taset_{N}} \sum_{\tb_{n}\in\tbset_{n}}  \prod_{\ell=1}^{n} \Pr[\mathscr{B}_{j_{\ell}}=\beta_{j_{\ell}}|\Tb_{\ell}^{-}=\tb_{\ell}^{-}, \Ta_{N}=\ta_{N}]\prod_{\ell=1}^{N} \Pr[\mathscr{A}_{i_{\ell}}=\alpha_{i_{\ell}}|\Ta^{-}_{\ell}=\ta^{-}_{\ell}]\nonumber\\
        &\phantom{\Pr_{S^{(n)}}[A=a , B=b \mid X=1 , Y}\bra{\psi} \left( {\QA^{1,\ta^{-}_{N}}}^{\dagger} \FA^{1,\ta_{N}}_{a} \QA^{1,\ta^{-}_{N}}  \otimes \idt  \right) \left( \idt \otimes {\QB^{y,\tb_{n}^{-}}}^{\dagger}\FB^{y,\tb_{n}}_{n,b} \QB^{y,\tb_{n}^{-}} \right) \ket{\psi} \,.
    \end{align}
    For every nonzero term in the above expression, the corresponding transcript $\tb^{-}_{n}$ has a nonzero probability of occurring and must also have $\Pr[\mathscr{B}_{j_n} = \beta_{j_n} \mid\Tb_n^- = \tb_n^-, \Ta_N = \ta_N]>0$, which means that box $j_{n}$ has nonzero probability of producing output $\beta_{j_{n}}$ when Bob gives it the input specified in transcript $\tb^{-}_{n}$. Thus, for each $\tb_n^-$, let $\beta_{j_n}' \in \mathcal{B}_{j_n}$ denote any output that has nonzero probability of occurring when given the input specified in the transcript $\tb^{-}_{n}$. Proposition~\ref{prop:equiv} guarantees that
    \begin{align}
        &\Pr_{S^{(n)}}[A=a , B=b \mid X=1 , Y=y]\nonumber\\
        &=\sum_{\ta_{N}\in\taset_{N}} \sum_{\tb_{n}\in\tbset_{n}}  \prod_{\ell=1}^{n} \Pr[\mathscr{B}_{j_{\ell}}=\beta_{j_{\ell}}|\Tb_{\ell}^{-}=\tb_{\ell}^{-}, \Ta_{N}=\ta_{N}]\prod_{\ell=1}^{N} \Pr[\mathscr{A}_{i_{\ell}}=\alpha_{i_{\ell}}|\Ta^{-}_{\ell}=\ta^{-}_{\ell}] \nonumber\\
        &\phantom{AAAAAAAAAAAAAAAAA}\bra{\psi} \left( {\QA^{1,\ta^{-}_{N}}}^{\dagger} \FA^{1,\ta_{N}}_{a} \QA^{1,\ta^{-}_{N}}  \otimes \idt  \right) \left( \idt \otimes {\QB^{y,\tb_{n}^{-}}}^{\dagger}\FB^{y,\tb_{n}^{-}\circ\beta_{j_{n}}'}_{n,b} \QB^{y,\tb_{n}^{-}} \right) \ket{\psi} \,\\
        &=\sum_{\ta_{N}\in\taset_{N}} \sum_{\smash{\tb^{-}_{n}}\in\tbset_{n}^{-}}\sum_{\beta_{j_{n}}\in\mathcal{B}_{j_{n}}}\prod_{\ell=1}^{n-1} \Pr[\mathscr{B}_{j_{\ell}}=\beta_{j_{\ell}}|\Tb_{\ell}^{-}=\tb_{\ell}^{-}, \Ta_{N}=\ta_{N}]\Pr[\mathscr{B}_{j_{n}}=\beta_{j_{n}}|\Tb_{n}^{-}=\tb_{n}^{-}, \Ta_{N}=\ta_{N}]\nonumber\\
        & \phantom{AA}\prod_{\ell=1}^{N} \Pr[\mathscr{A}_{i_{\ell}}=\alpha_{i_{\ell}}|\Ta^{-}_{\ell}=\ta^{-}_{\ell}] \bra{\psi} \left( {\QA^{1,\ta^{-}_{N}}}^{\dagger} \FA^{1,\ta_{N}}_{a} \QA^{1,\ta^{-}_{N}}  \otimes \idt  \right) \left( \idt \otimes {\QB^{y,\tb_{n}^{-}}}^{\dagger}\FB^{y,\tb_{n}^{-}\circ\beta_{j_{n}}'}_{n,b} \QB^{y,\tb_{n}^{-}} \right) \ket{\psi} \,\\
        \label{eqn:prob_s_n-1}
        &=\sum_{\ta_{N}\in\taset_{N}} \sum_{\smash{\tb^{-}_{n}}\in\tbset_{n}^{-}}  \prod_{\ell=1}^{n-1} \Pr[\mathscr{B}_{j_{\ell}}=\beta_{j_{\ell}}|\Tb_{\ell}^{-}=\tb_{\ell}^{-}, \Ta_{N}=\ta_{N}]\prod_{\ell=1}^{N} \Pr[\mathscr{A}_{i_{\ell}}=\alpha_{i_{\ell}}|\Ta^{-}_{\ell}=\ta^{-}_{\ell}] \nonumber\\
        &\phantom{AAAAAAAAAAAAAAAAA}\bra{\psi} \left( {\QA^{1,\ta^{-}_{N}}}^{\dagger} \FA^{1,\ta_{N}}_{a} \QA^{1,\ta^{-}_{N}}  \otimes \idt  \right) \left( \idt \otimes {\QB^{y,\tb_{n}^{-}}}^{\dagger}\FB^{y,\tb_{n}^{-}\circ\beta_{j_{n}}'}_{n,b} \QB^{y,\tb_{n}^{-}} \right) \ket{\psi} \,.
    \end{align}
    This shows that when $X=1$, Bob can always replace the NS box outcome he gets from the last box he uses by a value that has nonzero probability according to the transcript $\tb_{n}^{-}$ he has obtained up until that point, and the players can reproduce the same statistics that they do in the strategy $S^{(n)}$.
    We can therefore define a strategy $S^{(n-1)}$ where both players play exactly as they do in $S^{(n)}$ except Bob when he must use the $n^{\text{th}}$ \ns. Instead of using the $n^{\text{th}}$ \ns, he locally samples a value $\beta_{j_{n}}'$ according to the marginal distribution of box $j_{n}$ on input $v_{n}$. This ensures that the probabilities are also the same in $S^{(n)}$ and $S^{(n-1)}$ when $X=0$. He then uses this sampled value in the same way he would have used the true value from the $n^{\text{th}}$ \ns in the strategy $S^{(n)}$. This is summarised in Box~\ref{box:bob_strat}.
    
    Notice that the strategy $S^{(n-1)}$ is equivalent to Bob following the strategy $S^{(n)}$ until he must perform the $n^{\text{th}}$ quantum measurement and instead applies the following POVM:

\begin{equation}
    \FB^{y,\tb_{n-1}}_{n-1} = \left\{ \FB^{y,\tb_{n-1}}_{n-1,b} \right\}_{b \in \{0,1\}}\,,
\end{equation}
where
\begin{equation}
    \FB^{y,\tb_{n-1}}_{n-1,b} = \sum_{j \in \mathcal{J}(\tb_{n-1})} \sum_{v \in \mathcal{V}_{j}}\sum_{\beta_{j} \in \mathcal{B}_{j}} \Pr[\mathscr{B}_{j}=\beta_{j}|\Tb^{-}_{n}=\tb_{n-1}\circ (j, v)]\,\PiB^{y,\tb_{n-1}}_{j,v} \FB^{y,\tb_{n-1}\circ(j,v,\beta_{j})}_{n,b} \PiB^{y,\tb_{n-1}}_{j,v} \,.
\end{equation}
One can easily check that this is a POVM since conjugating a positive operator by a Hermitian operator yields a positive operator, the sum of positive operators is positive, and the sum gives the identity by a simple computation. Alice's strategy remains unchanged. 

We now show that the distributions over the players' final outputs are the same in $S^{(n-1)}$ and $S^{(n)}$.
When $X=0$,
\begin{align}
    &\Pr_{S^{(n-1)}}[A=a, B=b \mid X=0,Y=y]\nonumber\\
    &=\sum_{\tb_{n-1}\in\tbset_{n-1}} \prod_{\ell=1}^{n-1} \Pr[\mathscr{B}_{j_{\ell}}=\beta_{j_{\ell}}|\Tb_{\ell}^{-}=\tb_{\ell}^{-}]\bra{\psi}\!\left( \vphantom{F^A} \FA^{0}_{a}\otimes {\QB^{y,\tb_{n-1}^{-}}}^{\dagger}\FB^{y,\tb_{n-1}}_{n-1,b}\QB^{y,\tb_{n-1}^{-}} \right)\!\ket{\psi}\,.\\
    \intertext{Substituting the definition of $\FB^{y,\tb_{n-1}}_{n-1,b}$ gives}
    &=\sum_{\tb_{n-1}\in\tbset_{n-1}} \prod_{\ell=1}^{n-1}\Pr[\mathscr{B}_{j_{\ell}}=\beta_{j_{\ell}}|\Tb_{\ell}^{-}=\tb_{\ell}^{-}]\sum_{j \in \mathcal{J}(\tb_{n-1})}\sum_{v \in \mathcal{V}_{j}}\sum_{\beta_{j} \in \mathcal{B}_{j}}\Pr[\mathscr{B}_{j}=\beta_{j}|\Tb^{-}_{n}=\tb_{n-1}\circ (j, v)] \nonumber\\
    &\phantom{AAAAAAAAAAAAAAAAAA}\bra{\psi} \left( \FA^{0}_{a} \otimes {\QB^{y,\tb_{n-1}^{-}}}^{\dagger}\PiB^{y,\tb_{n-1}}_{j,v} \FB^{y,\tb_{n-1}\circ(j,v,\beta_{j})}_{n,b} \PiB^{y,\tb_{n-1}}_{j,v}\QB^{y,\tb_{n-1}^{-}} \right) \ket{\psi} \\
   &=\sum_{\tb_{n}\in\tbset_{n}} \prod_{\ell=1}^{n} \Pr[\mathscr{B}_{j_{\ell}}=\beta_{j_{\ell}}|\Tb_{\ell}^{-}=\tb_{\ell}^{-}]\bra{\psi}\!\left( \vphantom{F^A} \FA^{0}_{a}\otimes {\QB^{y,\tb_{n}^{-}}}^{\dagger}\FB^{y,\tb_{n}}_{n,b}\QB^{y,\tb_{n}^{-}} \right)\!\ket{\psi}\\
   &=\Pr_{S^{(n)}}[A=a , B=b \mid X=0 , Y=y]\,.
\end{align}
When $X=1$,
\begin{align}
    &\Pr_{S^{(n-1)}}[A=a , B=b \mid X=1 , Y=y] \nonumber\\
        &=\sum_{\ta_{N}\in \taset_{N}} \sum_{\tb_{n-1}\in\tbset_{n-1}} \prod_{\ell=1}^{n-1}\Pr[\mathscr{B}_{j_{\ell}}=\beta_{j_{\ell}}|\Tb_{\ell}^{-}=\tb_{\ell}^{-}, \Ta_{N}=\ta_{N}]\prod_{\ell=1}^{N} \Pr[\mathscr{A}_{i_{\ell}}=\alpha_{i_{\ell}}|\Ta^{-}_{\ell}=\ta^{-}_{\ell}] \nonumber\\
        &\phantom{AAAAAAAAAAAAAAAAAAAAA}\bra{\psi}\!\left({\QA^{1,\ta^{-}_{N}}}^{\dagger} \FA^{1,\ta_{N}}_{a} \QA^{1,\ta^{-}_{N}} \otimes {\QB^{y,\tb_{n-1}^{-}}}^{\dagger}\FB^{y,\tb_{n-1}}_{n-1,b}  \QB^{y,\tb_{n-1}^{-}} \right)\!\ket{\psi} \,.\\
        \intertext{Substituting the definition of $\FB^{y,\tb_{n-1}}_{n-1,b}$ gives}
         &=\sum_{\ta_{N}\in \taset_{N}} \sum_{\tb_{n-1}\in\tbset_{n-1}}\prod_{\ell=1}^{n-1}\Pr[\mathscr{B}_{j_{\ell}}=\beta_{j_{\ell}}|\Tb_{\ell}^{-}=\tb_{\ell}^{-}, \Ta_{N}=\ta_{N}]\prod_{\ell=1}^{N} \Pr[\mathscr{A}_{i_{\ell}}=\alpha_{i_{\ell}}|\Ta^{-}_{\ell}=\ta^{-}_{\ell}] \nonumber\\
         &\phantom{AAAAA}\sum_{j \in \mathcal{J}(\tb_{n-1})} \sum_{v \in \mathcal{V}_{j}}\sum_{\beta_{j} \in \mathcal{B}_{j}} \Pr[\mathscr{B}_{j}=\beta_{j}|\Tb^{-}_{n}=\tb_{n-1}\circ (j, v)] \nonumber\\
         &\phantom{AAAAAAAAA}\bra{\psi}\!\left({\QA^{1,\ta^{-}_{N}}}^{\dagger} \FA^{1,\ta_{N}}_{a} \QA^{1,\ta^{-}_{N}} \otimes {\QB^{y,\tb_{n-1}^{-}}}^{\dagger}\PiB^{y,\tb_{n-1}}_{j,v} \FB^{y,\tb_{n-1}\circ(j,v,\beta_{j})}_{n,b} \PiB^{y,\tb_{n-1}}_{j,v} \QB^{y,\tb_{n-1}^{-}} \right)\!\ket{\psi} \\
         &=\sum_{\ta_{N}\in \taset_{N}} \sum_{\tb_{n}^{-}\in\tbset_{n}^{-}}\prod_{\ell=1}^{n-1}\Pr[\mathscr{B}_{j_{\ell}}=\beta_{j_{\ell}}|\Tb_{\ell}^{-}=\tb_{\ell}^{-}, \Ta_{N}=\ta_{N}]\prod_{\ell=1}^{N} \Pr[\mathscr{A}_{i_{\ell}}=\alpha_{i_{\ell}}|\Ta^{-}_{\ell}=\ta^{-}_{\ell}] \nonumber\\
         &\phantom{AAAAA}\sum_{\beta_{j_{n}} \in \mathcal{B}_{j_{n}}} \Pr[\mathscr{B}_{j_{n}}=\beta_{j_{n}}|\Tb^{-}_{n}=\tb^{-}_{n}] \nonumber\\
         &\phantom{AAAAAAAAA}\bra{\psi}\!\left({\QA^{1,\ta^{-}_{N}}}^{\dagger} \FA^{1,\ta_{N}}_{a} \QA^{1,\ta^{-}_{N}} \otimes {\QB^{y,\tb_{n}^{-}}}^{\dagger} \FB^{y,\tb^{-}_{n}\circ\beta_{j_{n}}}_{n,b} \QB^{y,\tb_{n}^{-}} \right)\!\ket{\psi} \,.\\
         \intertext{For each $\tb_{n}^{-}$, let $\beta_{j_{n}}'$ denote any output of box $j_{n}$ that has nonzero probability of occurring when given the input specified in transcript $\tb^{-}_{n}$. Proposition~\ref{prop:equiv} guarantees that}
         &=\sum_{\ta_{N}\in \taset_{N}} \sum_{\tb_{n}^{-}\in\tbset_{n}^{-}}\prod_{\ell=1}^{n-1}\Pr[\mathscr{B}_{j_{\ell}}=\beta_{j_{\ell}}|\Tb_{\ell}^{-}=\tb_{\ell}^{-}, \Ta_{N}=\ta_{N}]\prod_{\ell=1}^{N} \Pr[\mathscr{A}_{i_{\ell}}=\alpha_{i_{\ell}}|\Ta^{-}_{\ell}=\ta^{-}_{\ell}] \nonumber\\
         &\phantom{AAAAA}\sum_{\beta_{j_{n}} \in \mathcal{B}_{j_{n}}} \Pr[\mathscr{B}_{j_{n}}=\beta_{j_{n}}|\Tb^{-}_{n}=\tb^{-}_{n}] \nonumber\\
         &\phantom{AAAAAAAAA}\bra{\psi}\!\left({\QA^{1,\ta^{-}_{N}}}^{\dagger} \FA^{1,\ta_{N}}_{a} \QA^{1,\ta^{-}_{N}} \otimes {\QB^{y,\tb_{n}^{-}}}^{\dagger} \FB^{y,\tb^{-}_{n}\circ\beta_{j_{n}}'}_{n,b} \QB^{y,\tb_{n}^{-}} \right)\!\ket{\psi} \,.\\
         \intertext{We can then sum out the dependence on $\beta_{j_{n}}$ to obtain}
         &=\sum_{\ta_{N}\in \taset_{N}} \sum_{\tb_{n}^{-}\in\tbset_{n}^{-}}\prod_{\ell=1}^{n-1}\Pr[\mathscr{B}_{j_{\ell}}=\beta_{j_{\ell}}|\Tb_{\ell}^{-}=\tb_{\ell}^{-}, \Ta_{N}=\ta_{N}]\prod_{\ell=1}^{N} \Pr[\mathscr{A}_{i_{\ell}}=\alpha_{i_{\ell}}|\Ta^{-}_{\ell}=\ta^{-}_{\ell}] \nonumber\\
         &\phantom{AAAAAAAAAAAAAAAAA}\bra{\psi}\!\left({\QA^{1,\ta^{-}_{N}}}^{\dagger} \FA^{1,\ta_{N}}_{a} \QA^{1,\ta^{-}_{N}} \otimes \idt \right)\left(\idt \otimes {\QB^{y,\tb_{n}^{-}}}^{\dagger} \FB^{y,\tb_{n}^{-}\circ\beta_{j_{n}}'}_{n,b} \QB^{y,\tb_{n}^{-}} \right)\!\ket{\psi} \,,\\
         \intertext{which is exactly equivalent to (\ref{eqn:prob_s_n-1}), and therefore}
         &=\Pr_{S^{(n)}}[A=a, B=b \mid X=1,Y=y]\,.
\end{align}
We then have that
    \begin{align}
    \Pr_{S^{(n-1)}}[A=a, B=b \mid X=x,Y=y]=\Pr_{S^{(n)}}[A=a, B=b \mid X=x,Y=y]\,,\\
    \intertext{and by the induction hypothesis we also have that}
    \Pr_{S^{(n-1)}}[A=a, B=b \mid X=x,Y=y]=\Pr_{S}[A=a, B=b \mid X=x,Y=y]\,.
\end{align}
This completes the induction argument. We then have that there exists a strategy $S^{(0)}$ that achieves the same winning probability as $S$ in which Alice plays as she would in the initial strategy $S$, and Bob applies a single POVM to determine his final output, and never uses the \nss. This means that Alice is the only player using the \nss in $S^{(0)}$ when $X=1$. There then exists an equivalent strategy $S'$ that achieves the same winning probability as $S$ where no player ever uses the \nss, namely the strategy where both players play as they do in $S^{(0)}$ except Alice when $X=1$ who locally samples the \ns outcomes according to their marginal distribution. 
\begin{mybox}
\renewcommand{\figurename}{Box}
    \setlength{\fboxsep}{8pt} 
    \fbox{
        \begin{minipage}{0.92\textwidth}
            \textbf{Bob's strategy $S^{(n-1)}$}
            \vspace{0.5em}
            \hrule
            \vspace{0.75em}
            
            \begin{enumerate}
                \item For $\ell \in \{1,\dots, n-1\}$:
                \begin{enumerate}
                    \item Perform the quantum measurement $\PiB^{y,\tb_{\ell-1}}$, where $\tb_{0}$ denotes an empty transcript, to obtain outputs $(j_{\ell}, v_{\ell})$.
                    \item Input $v_{\ell}$ into \ns $j_{\ell}$ to obtain output $\beta_{j_{\ell}}$.
                        \item Update $\tb_{\ell} = \tb_{\ell-1}\circ (j_{\ell}, v_{\ell}, \beta_{j_{\ell}})$.
                    \end{enumerate}
                    \item Perform the quantum measurement $\PiB^{y,\tb_{n-1}}$ to obtain outputs $(j_{n}, v_{n})$.
                    \item Update $\tb^{-}_{n} = \tb_{n-1}\circ \left(j_{n}, v_{n}\right)$.
                    \item Locally sample a value $\beta_{j_{n}}'$ according to the marginal distribution of box $j_{n}$ on input $v_{n}$.
                    \item Update $\tb_{n} = \tb^{-}_{n}\circ \beta_{j_{n}}'$.
                \item Apply POVM $\FB^{y,\tb_{n}}_{n}$ to obtain a final output $b$.
            \end{enumerate}
        \end{minipage}
    }
    \caption{A strategy for Bob using only $n-1$ \nss.}
    \label{box:bob_strat}
    \end{mybox}
\end{proof}

\end{document}